\documentclass[fleqn,12pt]{article}

\usepackage{amsmath,amssymb,amsfonts,amsthm}
\usepackage{mathtools}
\usepackage{geometry}
\usepackage{graphicx}
\usepackage{caption}
\usepackage{subcaption}
\usepackage{array}
\usepackage{booktabs}
\usepackage{color}
\usepackage{setspace}
\usepackage{sectsty}
\usepackage{comment}
\usepackage[multiple]{footmisc} 
\usepackage{pdflscape}
\usepackage{natbib}
\usepackage{hyperref}
\usepackage{cleveref}
\usepackage{enumitem}
\usepackage[normalem]{ulem}
\usepackage{natbib}

\setlist{itemsep=2pt, topsep=3pt, parsep=0pt, partopsep=0pt}

\newtheorem{proposition}{Proposition}
\newtheorem{lemma}{Lemma}
\newtheorem{assumption}{Assumption}

\newcolumntype{L}[1]{>{\raggedright\let\newline\\arraybackslash\hspace{0pt}}m{#1}}
\newcolumntype{C}[1]{>{\centering\let\newline\\arraybackslash\hspace{0pt}}m{#1}}
\newcolumntype{R}[1]{>{\raggedleft\let\newline\\arraybackslash\hspace{0pt}}m{#1}}
\usepackage{tikz}
\usetikzlibrary{arrows.meta,positioning}

\title{Evasion and Enforcement in VAT Networks%
  \thanks{I thank Bhaskar Dutta, Fernando Vega-Redondo, participants at the 2026 IEA World Congress in Belgrade, Universidad Alberto Hurtado, Universidad Andrés Bello
  and at the FGV-Rio Theory Workshop for helpful comments.}}

\author{Timo Hiller\thanks{\texttt{timo.hiller@econ.puc-rio.br}}}
\begin{document}

\begin{titlepage}
\maketitle

\begin{abstract}
\noindent This paper studies VAT evasion and enforcement in a directed supply network. The tax authority uses invoice matching and within-firm consistency monitoring to identify and penalize tax evasion.  Given the tax authority's policy, firms choose their purchase and sales reports. The reporting game has a unique Nash equilibrium. I characterize optimal monitoring for a tax authority that maximizes VAT revenue net of enforcement costs. The authority accounts for reporting responses at targeted firms and their
propagation through the supply network. I show that suppliers' reporting responses can reverse the ranking of monitoring targets by direct marginal revenue gains. For firm-level consistency monitoring, the marginal revenue effect is proportional to the product of a network multiplier and a measure of the
discrepancy in the firm's own reports.\\
\vspace{0in}
\bigskip
\end{abstract}

\setcounter{page}{0}
\thispagestyle{empty}
\end{titlepage}
\pagebreak \newpage

\section{Introduction} \label{sec:introduction}
Strengthening value-added tax (VAT) enforcement at one firm can change how much tax other firms in the supply network declare. The same purchase record that supports a buyer's claim for an input tax credit also allows the tax authority to check the supplier's declared sale. In a field experiment in Chile, \citet{pomeranz2015} finds that giving firms advance notice of an audit also increased VAT payments by their suppliers. The revenue gain from monitoring a firm more closely thus depends on how that firm and others in the network adjust their declarations.  In this paper, I ask how a tax authority should allocate enforcement across a supply network to maximize declared VAT revenue net of enforcement costs.\footnote{Under our model assumptions, total VAT due is fixed, so any increase in declared VAT reduces aggregate evasion by the same amount. Maximizing net revenue is therefore equivalent to minimizing the sum of evasion and enforcement costs.}

A firm's tax gap is the difference between the VAT it owes on its actual
sales and purchases and the VAT liability implied by its reported sales
and purchases. To characterize optimal enforcement, I decompose the marginal revenue
gain from monitoring each firm into the direct gain in its own declared
VAT and the change in VAT declared by its upstream suppliers. Monitoring the firm with the larger tax gap and the larger direct marginal
revenue gain can raise less revenue overall. This can happen because the difference in revenue effects at upstream
suppliers can outweigh the difference in direct marginal gains.

In our model, firms trade on a fixed, acyclic supply network.\footnote{
Acyclicity is a common assumption in models of production
and trading networks \citep{balbuzanovkotowski2024}.
Empirically, the prevalence of cycles varies across
industries. For instance, \citet{luo2012} find that only
0.1\% of supplier-buyer links in the Japanese automotive
industry belonged to directed cycles, compared
with 40.4\% in the electronics industry.} The value of each transaction is given, and firms simultaneously choose what to declare for each of their purchases and sales. Overstating purchases or understating sales lowers a firm's declared VAT liability. Firms weigh this gain against expected penalties, which reflect both the likelihood of detection and the fine imposed if a violation is detected. I assign the mismatch penalty to the supplier, since it issues the invoice. The buyer faces a separate
penalty for misreporting the purchase amount. As in a standard VAT system, final consumers are not required to report their purchases to the tax authority.\footnote{In S\~ao Paulo, a program that rewarded consumers
for requesting receipts increased firms' reported sales
\citep{naritomi2019}. In the model below, I can capture the
fact that receipts make sales to final consumers easier to
verify by raising the expected penalty for understating
those sales.} A separate firm-level consistency check penalizes a firm when its total reported sales differ from the amount implied by its total reported purchases and its expected sales-to-purchases ratio. A change in enforcement can alter a firm's purchase claims and, through
invoice matching, the sales its suppliers report to that firm. Within-firm
consistency monitoring can then lead those suppliers to revise their own
purchase claims, propagating the response farther upstream.

I first show that, for any feasible enforcement vector, the reporting game
has a unique Nash equilibrium. I then formulate the tax authority's
targeting problem. The authority chooses an enforcement vector to maximize
VAT revenue net of monitoring costs, anticipating the purchase and sales
reports that firms choose in equilibrium under each policy.\footnote{I follow the timing used by, for example,
\citet{reinganumwilde1985} and \citet{kuchumova2017} in tax enforcement
and by \citet{galeottigolubgoyal2020} in network targeting, i.e. with the
authority choosing its policy before agents act. A firm's incentive to
report strategically to influence the tax authority's policy is outside of the scope of the current paper.  These effects are likely to be small if the authority bases its policy on reporting patterns across many firms and gives little weight to any single filing.}
The direct revenue effect of tighter monitoring at one firm includes changes in both its reported purchases and its reported sales to downstream customers. The total marginal revenue effect equals this direct effect plus a finite sum of contributions along upstream supply
paths. If several paths reach the same supplier, the effects along those paths
sum to the VAT rate times the change in that supplier's reported value added.

For firm-level consistency monitoring, the marginal revenue effect is
proportional to the product of the firm's reporting residual and a
network multiplier. This residual equals total reported sales minus
the firm's actual sales-to-purchases ratio times total reported
purchases. It captures the extent to which the firm's reported sales
and purchases deviate from their actual proportions. The magnitude
of the residual determines how strongly tighter monitoring affects
the firm's reporting incentives, and the multiplier translates this
effect into changes in VAT revenue at the monitored firm and its
upstream suppliers.

Our analysis builds on the theory of optimal tax administration.
\citet{keenslemrod2017} relate the optimal use of an enforcement instrument
to its revenue effects and costs. They show that revenue recovered
through audits can understate the total gain from expanding audit
coverage when it also deters evasion elsewhere. \citet{dasguptagang2003} study a two-tier economy in which
the tax authority chooses industry-specific audit probabilities
and invoice-matching rates. They show that sufficiently intensive
auditing and matching can induce firms to report sales truthfully
even when audits alone lead them to declare no sales. I study equilibrium reporting on an acyclic network and characterize the optimal VAT monitoring policy.\footnote{\citet{fedeliforte1999} study selective enforcement in
a VAT chain where the buyer and seller bargain over the amount the seller
invoices. They give conditions under which inducing a retailer to insist
on a full invoice deters concealment farther upstream. In a model of
informality, \citet{depaulascheinkman2010} show that stronger enforcement
at one production stage can increase formality at another through changes
in intermediate-good prices.}

Our targeting result also relates to work on interventions in networks. \citet{galeottigolubgoyal2020} study a planner who changes individuals' returns to effort. When efforts are strategic complements and the intervention budget is large, the optimal changes in incentives are approximately proportional to eigenvector centrality. In a closer tax application, \citet{gamannossirablen2020} model taxpayers who care about their consumption relative to that of their peers. Knowledge of these comparisons helps the authority infer evasion from income tax declarations and direct audits to taxpayers with the most predicted evasion. In our setting, the authority uses trading relationships to predict how declarations will change if it tightens monitoring. 

Empirical studies show that when enforcement leads firms to
report higher sales to some customers, they may limit the
resulting increase in declared VAT by reporting higher
purchases from suppliers or lower sales to other customers. Enforcement
can also affect how much VAT their trading partners pay. In Paraguay, \citet{best2025} find that sellers notified of
discrepancies with their customers' purchase records increased
both their reported sales and their reported purchases.
The latter response partly offset the former, but both
declared VAT liabilities and payments increased.
In Uganda, \citet{almunia2025} study the effects of letters
sent by the tax authority to flag cases in which a buyer
reported a larger purchase than its supplier reported as a
sale. Even when only the buyer received a letter, its
supplier became more likely to correct the sale.
Across treatment groups, sellers partly offset higher reported
sales to VAT-registered firms by reporting lower sales to
final consumers, leaving a modest
increase in declared VAT liability.
In China, \citet{liwangforthcoming} find that closing a loophole
that allowed agricultural processors to issue their own purchase
invoices raised VAT payments both at the processors and among
their downstream customers, who claimed fewer input credits.

Section~\ref{sec:model} introduces the supply network, firms' reporting decisions, and the tax authority's enforcement instruments. Section~\ref{sec:analysis} characterizes the reporting equilibrium and derives the optimal targeting rule. A numerical example shows how upstream responses can reverse the ranking of firms by the marginal revenue gain at the targeted firm. Section~\ref{sec:conclusion} concludes.

\section{Model Description} \label{sec:model}

I consider a finite set of strategic VAT firms $N=\{1,2,\ldots,n\}.$ Firms are connected through a directed supply network. The set $L$ contains all sales links from VAT firms to their customers. A link $(i\to j)\in L$ represents a sale by firm $i$. The customer $j$ may be either another VAT firm, $j\in N$, or a final consumer, $j\notin N$. Goods flow in the direction of the arrow $i\to j$, while payments flow in the opposite direction.

Let $L^B:=\{(i\to j)\in L:j\in N\}$ denote the set of firm-to-firm links, i.e. links whose buyer is also a VAT firm. I assume that the firm-to-firm supply network is connected and is acyclic. I label firms
in a topological order, so that $i<j$ whenever
$(i\to j)\in L^B$.\footnote{See, for example,
\citet{bangjensen2007}.} Final consumers are assigned fixed, distinct indices greater than $n$.
 I adopt this ordering as the
global reference for indexing all firm- and link-level quantities below. For each firm $i\in N$, define its upstream VAT-firm suppliers by $U_i:=\{k\in N:(k\to i)\in L^B\},$ and its downstream customers by $D_i:=\{j:(i\to j)\in L\}.$ Thus, $D_i$ may include both VAT-firm customers and final consumers. When needed, I write $D_i^B:=D_i\cap N$ for the set of downstream VAT-firm customers of firm $i$. A source node is a
firm $i$ with $U_i=\emptyset$. A sink firm is a VAT firm with no downstream
VAT-firm customers, $D_i^B=\emptyset$.

Final consumers do not submit buyer-side VAT reports or claim input credits and therefore are not players in the reporting game. The selling firm chooses the corresponding sales reports, which enter its total declared sales. For each sales link $(i\to j)\in L$, I write $s_{ij}>0$ for the true sales
value of firm $i$'s sale to customer $j$.\footnote{All true and reported transaction values are measured net of VAT, and $\tau$ is the tax-exclusive rate. An equivalent formulation expresses these values inclusive of VAT by multiplying them by $1+\tau$ and uses the tax-inclusive rate $\tau'=\tau/(1+\tau)$. Dividing the quadratic penalty coefficients by $(1+\tau)^2$ then preserves all monetary payoffs and VAT liabilities at corresponding report profiles. After relabeling the tax rate and penalty coefficients, the reporting game retains exactly the same functional form.} If $j\in N$, the same transaction is
also a purchase by firm $j$, and I write $p_{ji}>0$ for the corresponding true
purchase value, with $s_{ij}=p_{ji}.$ If $j\notin N$, the customer is a final consumer and there is no corresponding
VAT purchase report. True transaction values are exogenous.

Firm $i$ chooses declared purchases for transactions with its upstream VAT-firm
suppliers and declared sales for transactions with its downstream customers.
Thus firm $i$ chooses $\hat p_{ij}$ for each supplier $j\in U_i$ and
$\hat s_{ij}$ for each customer $j\in D_i$. Final-consumer sales are included
among the sales reports, but final consumers do not choose corresponding
purchase reports.

Firm $i$'s strategy is therefore
\[
\hat{x}_i
:=
\begin{bmatrix}
\hat{p}_i\\[2pt]
\hat{s}_i
\end{bmatrix}
=
\begin{bmatrix}
(\hat{p}_{ij})_{j\in U_i}\\[2pt]
(\hat{s}_{ij})_{j\in D_i}
\end{bmatrix}
\in \mathbb{R}^{|U_i|+|D_i|},
\]

with entries ordered by increasing supplier and customer indices.

I define the strategy profile
\[
\hat x
:=
\bigl(\hat x_1^\top,\ldots,\hat x_n^\top\bigr)^\top
\in\mathbb R^d,
\]
where $d$ is the total number of strategic reports. Since every link in $L$
generates one seller-side sales report and only links in $L^B$ generate
buyer-side purchase reports, $d=|L|+|L^B|.$ In the special case in which all links are firm-to-firm links,
$L^B=L$ and $d=2|L|$. Each firm's strategy space is
$\mathcal X_i:=\mathbb R^{|U_i|+|D_i|}$, and the joint
strategy space is
$\mathcal X:=\prod_{i\in N}\mathcal X_i=\mathbb R^d$.
I similarly define the vector of true transaction values for firm $i$ as:
\[
x_i
:=
\begin{bmatrix}
p_i\\[2pt]
s_i
\end{bmatrix}
=
\begin{bmatrix}
(p_{ij})_{j\in U_i}\\[2pt]
(s_{ij})_{j\in D_i}
\end{bmatrix}
\in \mathbb{R}^{|U_i|+|D_i|},
\]

using the same within-firm ordering as in $\hat{x}_i$, and construct the global true transaction vector as:
\[
x
:=
\bigl(x_1^\top,\ldots,x_n^\top\bigr)^\top
\in \mathbb R^d.
\]
I use the same ordering in $\hat x$ and $x$ so that each report
is aligned with its corresponding true transaction value.
 
Let
\[
\hat v_i
=
\sum_{j\in D_i}\hat s_{ij}
-
\sum_{k\in U_i}\hat p_{ik}
\]
denote firm $i$'s declared value added. Analogously, let
\[
v_i
=
\sum_{j\in D_i}s_{ij}
-
\sum_{k\in U_i}p_{ik}
\]
denote firm $i$'s true value added. For firms with positive input purchases, define 
\[
\rho_i
:=
\frac{\sum_{j\in D_i}s_{ij}}
{\sum_{k\in U_i}p_{ik}}.
\]
The reporting environment is summarized by the coefficient vector $\theta:=(\alpha,\beta,\delta,\phi),$ where $\alpha:=\{\alpha_{ij}:i\in N,\ j\in U_i\}, \beta:=\{\beta_{ij}:i\in N,\ j\in D_i\},$ $\delta:=\{\delta_{ij}:i\in N,\ j\in D_i^B\}, \text{ and }
\phi:=\{\phi_i:i\in N,\ U_i\neq\emptyset\}.$

The VAT rate $\tau$ and the true transaction vector $x$ are
fixed throughout the reporting game. The associated input-output
coefficients $\rho_i$, defined above, are therefore also fixed. For source firms
($U_i=\emptyset$), the internal-consistency term is
omitted and there is no consistency-monitoring instrument.
To write the payoff uniformly across firms, I set
$\rho_i=\phi_i=0$ for source firms as a notational
convention.

Firm $i$'s payoff is given by
\begin{align*}
\Pi_i(\hat x;x,\tau,\rho,\theta)
&= \tau(v_i-\hat v_i) \\
&\quad
-\sum_{j\in U_i}\alpha_{ij}(p_{ij}-\hat p_{ij})^2
-\sum_{j\in D_i}\beta_{ij}(s_{ij}-\hat s_{ij})^2 \\
&\quad
-\sum_{j\in D_i^B}\delta_{ij}(\hat s_{ij}-\hat p_{ji})^2 \\
&\quad
-\phi_i\left(
\sum_{j\in D_i}\hat s_{ij}
-
\rho_i\sum_{j\in U_i}\hat p_{ij}
\right)^2 .
\end{align*}
Since $x$, $\tau$, and $\rho$ are fixed throughout the equilibrium analysis, I often suppress them and write $\Pi_i(\hat x;\theta)$.
I next comment on each term of the payoff function. The first term measures the reduction in declared VAT liability
relative to truthful reporting, $\tau(v_i-\hat v_i)$.
It creates incentives to underreport sales and overstate purchases.
Misreporting is risky: concealment penalties arise when reported values diverge from true transaction values, for both purchases and sales (second and third terms).  Cross-firm inconsistency is penalized on firm-to-firm links. Since the seller issues the tax invoice and the buyer's purchase record is used to support input-credit claims, I assign the discrepancy penalty to mismatches between the seller's declared sale and the buyer's corresponding purchase record (fourth term). On final-consumer links, there is no buyer-side VAT report, so no such discrepancy term is present. Finally, an internal consistency term penalizes incoherent patterns between a firm’s upstream purchases and downstream sales (fifth term). 
I use $\rho_i$ as a reduced-form input-output coefficient that captures the
expected relationship between firm $i$'s reported sales and reported purchases. The internal consistency term penalizes deviations from this relationship.
For source nodes ($U_i=\varnothing$ or $\sum_k p_{ik}=0$) I set $\phi_i=0$ and drop the term.

Each of these penalties is modeled as a quadratic cost in the magnitude of deviation. This reflects the idea that larger discrepancies raise greater suspicions and are more likely to be flagged for audit or enforcement. Formally, the quadratic functional form can be micro-founded locally by assuming i) that the probability of detection increases linearly with the deviation and ii) that the penalty upon detection is proportional to the misreporting amount. This yields an expected cost that is quadratic in the deviation. A formal derivation is provided in Appendix A. 

I define the VAT evasion game $\Gamma(\theta)$ as the simultaneous-move game in which each firm $i\in N$ chooses $\hat x_i\in\mathcal X_i$ to maximize
\[
\Pi_i(\hat x_i;\hat x_{-i},\theta).
\]
A profile $\hat x^*$ is a pure-strategy Nash equilibrium of $\Gamma(\theta)$ if, for every $i$ and every $\hat x_i\in\mathcal X_i$,
\[
\Pi_i(\hat x_i^*;\hat x_{-i}^*,\theta)\ \ge\ \Pi_i(\hat x_i;\hat x_{-i}^*,\theta).
\]

\section{Analysis} \label{sec:analysis}

\subsection{Equilibrium Analysis}

I begin by characterizing equilibrium reporting for a fixed enforcement vector $\theta$. I impose strictly positive coefficients on the penalties for purchase and sales misreporting, ensuring that each firm's payoff is strictly concave in its own reports. The coefficients on cross-firm discrepancy and within-firm consistency penalties need only be nonnegative, allowing either form of checking to be absent. The following assumption formalizes these restrictions.

\begin{assumption}[Penalty regularity]\label{ass:strict-penalties}
For every firm $i\in N$, $\alpha_{ij}>0\text{ for all  }j\in U_i,
\beta_{ij}>0\text{ for all }j\in D_i,$ $\delta_{ij}\ge0\text{ for all }j\in D_i^B, \phi_i\ge0 \text{ for all }i\in N.$
\end{assumption}

I first establish that each firm's payoff is strictly concave in its own declarations, holding the declarations of other firms fixed.

\begin{lemma} \label{lem:positive-definite-hessian}
For every \( i \in N \) and every \( \hat{x} \in \mathcal{X} \), the Hessian \( \nabla^2_{\hat{x}_i} \Pi_i(\hat{x}; x,\theta) \) is negative definite for the given $x$ and $\theta$.
\end{lemma}

Given the quadratic payoff structure, Lemma 1 implies that each firm's best response is uniquely characterized by its first-order conditions. Since each firm responds only to the purchase declarations of its downstream VAT-firm customers, acyclicity allows these conditions to be solved recursively, starting with firms that have no such customers and proceeding upstream. The following proposition establishes existence and uniqueness of equilibrium and characterizes equilibrium declarations through a linear system.

\begin{proposition}[Unique equilibrium and linear representation]
\label{prop:uniqueness}
Under Assumption~\ref{ass:strict-penalties}, the game $\Gamma(\theta)$ admits a
unique Nash equilibrium. Moreover, the equilibrium declaration vector is given by
\[\hat x^*(\theta)
=
Q(\theta)^{-1}b(\theta,x),\]
where $Q(\theta)$ and $b(\theta,x)$ are defined by the stacked first-order
system $F(\hat x;\theta,x)=b(\theta,x)-Q(\theta)\hat x.$
\end{proposition}

The proof of Proposition~\ref{prop:uniqueness} is given in Appendix~\ref{sec:appendixB}. The proof also constructs the global linear first-order system used below. Stacking all firms' first-order conditions, let
\[
F(\hat x;\theta,x) := (\nabla_{\hat{x}_1} \Pi_1, \dots, \nabla_{\hat{x}_n} \Pi_n)^\top.
\]
Because payoffs are linear-quadratic, there exist a matrix $Q(\theta)$ and a
vector $b(\theta,x)$ such that
\[
F(\hat x;\theta,x)=b(\theta,x)-Q(\theta)\hat x.
\]
Here and below, the VAT rate $\tau$ and the coefficients $\rho$ are fixed
primitives and are suppressed from the notation.

The Nash equilibrium condition is  $Q(\theta)\hat{x}^*=b(\theta,x),$ and Proposition~\ref{prop:uniqueness} implies that $Q(\theta)$ is invertible, so $\hat{x}^*=Q(\theta)^{-1}b(\theta,x)$.

\begin{proposition}[Admissible equilibrium declarations]
\label{prop:admissible-equilibrium}
Suppose Assumption~\ref{ass:strict-penalties} holds. There exist thresholds
$\underline\beta>0$, $\overline\delta>0$, and $\overline\phi>0$ such that if $\beta_{ij}\ge \underline\beta
\text{ for all } i\in N,\ j\in D_i,$ $\delta_{ij}\le \overline\delta
\text{ for all } i\in N,\ j\in D_i^B, \phi_i\le \overline\phi
\text{ for all }i\in N,$ then there exists $\bar p>0$ for which the unique Nash equilibrium satisfies $0\le \hat p^*_{ij}\le \bar p
\text{ for all } i\in N,\ j\in U_i,$ and $0\le \hat s^*_{i\ell}\le s_{i\ell}
\text{ for all } i\in N,\ \ell\in D_i.$ 
\end{proposition}

Proposition~\ref{prop:admissible-equilibrium} gives sufficient
conditions under which equilibrium purchase reports are nonnegative
and bounded above by a finite cap, while equilibrium sales reports
lie between zero and true sales. Strong enough sales-misreporting
penalties prevent tax-saving incentives from driving sales reports
below zero. Keeping discrepancy and consistency penalties sufficiently
small limits the pressure to raise sales reports in response to
inflated purchase declarations, whether submitted by customers or by
the firm itself. Small consistency penalties also limit adjustments
among the firm's own reports that could otherwise produce negative
purchase declarations. Positive purchase-misreporting penalties
provide a finite upper bound on purchase reports, without requiring
them to lie below true purchases. The proof in
Appendix~\ref{sec:appendixB} establishes these bounds without imposing
them as constraints on firms' choices.

\subsubsection*{Comparative Statics}

I next characterize how equilibrium reports respond to a marginal
change in an enforcement coefficient $z$ in $\theta$, holding $\tau$,
$x$, $\rho$, and all other enforcement coefficients fixed.
Under Assumption~\ref{ass:strict-penalties}, the unrestricted
equilibrium is differentiable in the enforcement coefficients.
At a zero coefficient, the derivative is understood along feasible
increases. Differentiating the equilibrium condition
$Q(\theta)\hat x^*(\theta)=b(\theta,x)$ gives
\[
\frac{\partial \hat x^*(\theta)}{\partial z}
=
Q(\theta)^{-1}
\left[
\frac{\partial b(\theta,x)}{\partial z}
-
\frac{\partial Q(\theta)}{\partial z}\hat x^*(\theta)
\right].
\]

The bracketed term measures the direct change in firms' marginal
reporting incentives, evaluated at the current equilibrium with all
declarations held fixed. For example, when a firm's total declared
sales fall below $\rho_i$ times its total declared purchases,
increasing $\phi_i$ directly strengthens incentives to raise sales
reports and lower purchase reports. The matrix $Q(\theta)^{-1}$
translates the incentive change into adjustments within the affected
firm and any resulting spillovers to upstream firms. In general,
the signs and magnitudes of equilibrium reporting responses depend
on both the initial incentive change and these reporting interactions.

\subsubsection*{Recovering Model-Implied True Transactions}

The equilibrium analysis determines firms' declarations for given
true transaction values. Before turning to targeting, I use this
relationship in reverse to recover model-implied true transactions
from observed declarations. This recovery supplies the benchmarks
used to calculate tax gaps and evaluate enforcement counterfactuals.
The marginal revenue effects of consistency monitoring derived
below can be computed directly from declarations and known
primitives, without separately recovering $x$.

For recovery of the full vector $x$, I assume that the authority
observes the supply-network structure, i.e. which seller-customer
links exist, including links to final consumers, and the full
vector of reported transaction values $\hat x^*$. Observing this
structure identifies trading relationships, but does not reveal
the true transaction values on those links, which are the quantities
to be recovered. I also assume that the authority knows the VAT
rate $\tau$, the enforcement parameters $\theta$, and the
productivity coefficients $\rho$.
For firms with positive input purchases, the coefficients $\rho_i$
are treated as known sales-to-input ratios; the recovery formula
does not identify these ratios jointly with $x$. In an empirical
implementation, the enforcement parameters and productivity
coefficients would have to be observed, estimated, or calibrated
from penalty rules, audit data, enforcement records, and
input-output information.

Let
\[
d_i(\tau)
:=
\begin{bmatrix}
\tau \mathbf{1}_{|U_i|}\\[2pt]
-\tau \mathbf{1}_{|D_i|}
\end{bmatrix},
\qquad
d(\tau)
:=
\bigl(d_1(\tau)^\top,\ldots,d_n(\tau)^\top\bigr)^\top.
\]
Thus, $d(\tau)$ collects the direct tax incentives in the
first-order conditions: a $+\tau$ term on each reported purchase
coordinate and a $-\tau$ term on each reported sales coordinate.

Let $B(\theta)\in\mathbb R^{d\times d}$ denote the diagonal matrix
with entries $2\alpha_{ij}$ on purchase coordinates and
$2\beta_{i\ell}$ on sales coordinates, using the same ordering
as $x$ and $\hat x$. The stacked first-order conditions can
therefore be written as
$Q(\theta)\hat x^*=B(\theta)x+d(\tau)$.

\begin{proposition}[Recovery of model-implied true transactions]
\label{prop:model-implied-recovery}
Suppose $\hat x^*$ is an equilibrium declaration profile of the
unrestricted reporting game, and suppose the tax authority knows
$(\tau,\theta,\rho)$ and the supply network. If $\alpha_{ij}>0$
and $\beta_{i\ell}>0$ for all relevant links, then the model-implied
true transaction vector $x$ is uniquely determined by $\hat x^*$
and these primitives. In particular, 
\[
x
=
B(\theta)^{-1}
\left(
Q(\theta)\hat x^* - d(\tau)
\right).
\]
\end{proposition}

\subsection{Optimal Targeting}

I now formulate the targeting problem, in which the authority
chooses the enforcement vector $\theta=(\alpha,\beta,\delta,\phi)$,
while all remaining parameters are taken to be fixed primitives.
To evaluate enforcement interventions, the authority also needs
the marginal cost of using each instrument. Let $K(\theta)$ denote
the enforcement cost associated with the vector of enforcement
intensities $\theta$.

For any enforcement vector $\theta$ satisfying
Assumption~\ref{ass:strict-penalties}, let $\hat x^*(\theta)$ denote
the unique equilibrium declaration profile. Define the vector
$h\in\mathbb R^d$ by
\[
h^\top \hat x
=
\sum_{i\in N}\hat v_i
=
\sum_{i\in N}
\left(
\sum_{\ell\in D_i}\hat s_{i\ell}
-
\sum_{j\in U_i}\hat p_{ij}
\right),
\]
where, under the ordering
$\hat x_i=(\hat p_i^\top,\hat s_i^\top)^\top$, the vector $h$
has entry $-1$ on each purchase declaration and $+1$ on each
sales declaration.

Declared VAT revenue is
\[
R(\theta)
:=
\tau \sum_{i\in N}\hat v_i^*(\theta)
=
\tau h^\top \hat x^*(\theta).
\]
The authority chooses enforcement intensities to maximize
declared VAT revenue net of enforcement costs:
\[
\max_{\theta\in\Theta}
\left\{
R(\theta)-K(\theta)
\right\}
=
\max_{\theta\in\Theta}
\left\{
\tau h^\top \hat x^*(\theta)-K(\theta)
\right\}.
\]

I interpret the targeting problem as a benchmark. The authority
knows the VAT rate $\tau>0$, the supply-network structure, the
enforcement cost function $K$, and the primitives needed to
compute equilibrium declarations, including $\rho$. The network
structure specifies which seller--customer links exist; their
true transaction values are collected in $x$. These values are
either recovered from declarations observed under a known
baseline enforcement vector $\theta^0$, using
$(\tau,\theta^0,\rho)$ as in
Proposition~\ref{prop:model-implied-recovery}, or estimated using
audit and enforcement data. The resulting vector $x$ is held
fixed when evaluating alternative enforcement policies
$\theta$.\footnote{
In principle, changes in VAT enforcement may affect firms'
trading relationships and production decisions. I abstract
from such responses and characterize the optimal allocation
of enforcement instruments conditional on a given transaction
network. This interpretation is natural over a horizon in
which reporting behavior can adjust more readily than trading
relationships or production.
}
The authority chooses $\theta$ anticipating the equilibrium
reporting response $\hat x^*(\theta)$.

\begin{assumption}[Targeting problem]
\label{ass:targeting}
The authority chooses an enforcement vector
$\theta=(\alpha,\beta,\delta,\phi)$ from the feasible set
\[
\Theta
:=
\left\{
\theta=(\alpha,\beta,\delta,\phi):
\begin{aligned}
\underline\alpha
&\le \alpha_{ij}\le\widetilde\alpha
&& i\in N,\ j\in U_i,\\
\underline\beta
&\le \beta_{i\ell}\le\widetilde\beta
&& i\in N,\ \ell\in D_i,\\
0
&\le \delta_{i\ell}\le\widetilde\delta
&& i\in N,\ \ell\in D_i^B,\\
0
&\le \phi_i\le\widetilde\phi
&& i\in N,\ U_i\neq\emptyset
\end{aligned}
\right\}.
\]
For source firms, $\phi_i=0$ remains a convention rather than
a policy choice.

The lower bounds $\underline\alpha>0$ and $\underline\beta>0$
are fixed baseline enforcement levels, with $\underline\beta$
chosen large enough for the admissibility condition in
Proposition~\ref{prop:admissible-equilibrium}.
The upper bounds are finite and satisfy
$\widetilde\alpha\ge\underline\alpha$,
$\widetilde\beta\ge\underline\beta$, and
$\widetilde\delta,\widetilde\phi\ge0$.
They represent institutional limits on feasible enforcement
intensity and need not lie below the thresholds ensuring
the reporting bounds in
Proposition~\ref{prop:admissible-equilibrium}.

The enforcement cost function $K$ is twice continuously
differentiable on an open set containing $\Theta$,
nondecreasing in each enforcement instrument, and satisfies
$\nabla^2 R(\theta)-\nabla^2 K(\theta)\prec0
\text{ for all }\theta\in\Theta$.
\end{assumption}

The following discussion clarifies the role of
Assumption~\ref{ass:targeting}. The lower bounds on $\alpha$
and $\beta$ represent minimal baseline enforcement levels.
In this benchmark, the tax authority cannot eliminate
baseline audit exposure or statutory penalties for purchase
and sales misreporting; it chooses enforcement intensities
above these baseline levels. Technically, these lower bounds
ensure that every feasible enforcement policy satisfies
Assumption~\ref{ass:strict-penalties}, and hence induces a
well-defined reporting game with a unique equilibrium.
The finite upper bounds make the policy set compact.
Together with continuity, this ensures existence of an
optimal policy. The curvature restriction makes
$R(\theta)-K(\theta)$ strictly concave, ensuring uniqueness
and making the first-order and boundary conditions
jointly sufficient for optimality.

The compact policy bounds do not by themselves imply that
the induced reporting equilibrium satisfies the bounds in
Proposition~\ref{prop:admissible-equilibrium}. Given the
positive lower bound $\underline\alpha$, the thresholds
$\overline\delta$ and $\overline\phi$ in that proposition
can be chosen uniformly over the feasible purchase-penalty
coefficients. If marginal enforcement costs are sufficiently
high that the optimal discrepancy and consistency
instruments satisfy
$\delta^*_{i\ell}\le\overline\delta$ and
$\phi_i^*\le\overline\phi$, then
Proposition~\ref{prop:admissible-equilibrium} applies at
$\theta^*$.\footnote{
Since $\Theta$ is compact and $R$ is continuously
differentiable, there exist finite nonnegative constants
$M_\delta$ and $M_\phi$ such that
$\partial R(\theta)/\partial\delta_{i\ell}\le M_\delta$
and
$\partial R(\theta)/\partial\phi_i\le M_\phi$
for all relevant instruments and all $\theta\in\Theta$.
A sufficient condition is
\[
\begin{aligned}
\frac{\partial K(\theta)}{\partial\delta_{i\ell}}
&\ge M_\delta
&&\text{whenever }\delta_{i\ell}\ge\overline\delta,\\
\frac{\partial K(\theta)}{\partial\phi_i}
&\ge M_\phi
&&\text{whenever }\phi_i\ge\overline\phi,
\end{aligned}
\]
throughout $\Theta$. Reducing a coordinate above its
threshold to that threshold cannot lower net revenue.
Uniqueness of the optimum therefore rules out an optimal
coordinate strictly above the threshold.
For example, with
$K(\theta)=\frac{\kappa}{2}\sum_z\theta_z^2$,
the inequalities
$\kappa\overline\delta\ge M_\delta$ and
$\kappa\overline\phi\ge M_\phi$
suffice for this argument, provided $\kappa$ also satisfies
the curvature restriction in
Assumption~\ref{ass:targeting}.
}

To express the targeting condition in terms of network
propagation, write
\[
Q(\theta)=D(\theta)-A(\theta),
\]
where $D(\theta)$ is the block-diagonal part of
$Q(\theta)$, with diagonal blocks $Q_{ii}(\theta)$,
and $A(\theta):=D(\theta)-Q(\theta)$.
Thus $A(\theta)$ has zero diagonal blocks and
off-diagonal blocks $-Q_{ij}(\theta)$.

For each scalar enforcement instrument $z$, define
the local first-order-condition perturbation
\[
u_z(\theta)
:=
\frac{\partial b(\theta,x)}{\partial z}
-
\frac{\partial Q(\theta)}{\partial z}
\hat x^*(\theta).
\]
This is the change in firms' reporting incentives
generated by instrument $z$, evaluated at the current
equilibrium before reports adjust.
For a freely chosen instrument $z$, write
$[\underline z,\overline z]$ for its feasible interval,
with $\underline z<\overline z$.

\begin{proposition}[Optimal targeting and network propagation]
\label{prop:optimal-targeting}
For every enforcement vector $\theta$ satisfying
Assumption~\ref{ass:strict-penalties},
\begin{equation}
Q(\theta)^{-1}
=
\sum_{r=0}^{n-1}
\left(D(\theta)^{-1}A(\theta)\right)^r
D(\theta)^{-1}.
\label{eq:targeting-path-inverse}
\end{equation}

Suppose, in addition, that
Assumption~\ref{ass:targeting} holds.
Then the authority's targeting problem
\[
\max_{\theta\in\Theta}
\left\{R(\theta)-K(\theta)\right\}
\]
has a unique solution $\theta^*$.
For any freely chosen enforcement instrument $z$
with $\underline z<z^*<\overline z$,
\begin{equation}
\tau h^\top
\sum_{r=0}^{n-1}
\left(D(\theta^*)^{-1}A(\theta^*)\right)^r
D(\theta^*)^{-1}u_z(\theta^*)
=
\frac{\partial K(\theta^*)}{\partial z}.
\label{eq:optimal-targeting-path}
\end{equation}
If $z^*=\underline z$, the left-hand side of
\eqref{eq:optimal-targeting-path} is weakly smaller
than the right-hand side. If $z^*=\overline z$,
it is weakly larger.
\end{proposition}

The proposition expresses the marginal revenue value
of enforcement as a finite Bonacich-type path expansion.
The vector $u_z(\theta)$ is the initial perturbation
of the first-order conditions, rather than a change
in reports. The term
\[
D(\theta)^{-1}u_z(\theta)
\]
translates this perturbation into reporting adjustments
within the directly affected firm or firms, holding
other firms' reports fixed.

Premultiplication by $D(\theta)^{-1}A(\theta)$
transmits these adjustments across one firm-to-firm
interaction and incorporates the receiving firm's
own reporting response. Accordingly, the term with
$r=1$ captures one-step spillovers, while higher powers
capture propagation along longer paths.
In the baseline model, these effects propagate upstream,
from buyers' purchase declarations to their suppliers'
sales declarations. Acyclicity makes the expansion
finite.

Premultiplying the reporting responses by $\tau h^\top$
converts them into changes in declared VAT revenue.
At an interior optimum, the authority equates the sum
of these revenue effects to the marginal enforcement
cost. At a feasible bound, the corresponding inequality
accounts for the unavailable direction of adjustment.

The path representation identifies the channels through
which enforcement affects revenue, but does not by itself
establish that individual reporting responses, spillover
contributions, or total marginal revenue effects are
positive. Their signs depend on the local perturbation,
the within-firm responses, and the revenue aggregation.
Moreover, the path identity holds under the maintained
acyclic network structure and penalty regularity; the
additional targeting assumptions establish existence
and uniqueness of the optimal policy.

\subsubsection*{Interpretation: Propagation Through the VAT Paper Trail}

The source of these spillovers is the VAT paper trail. For any
firm-to-firm link \(i\to j\), the seller's payoff contains the
discrepancy term
\[
-\delta_{ij}(\hat s_{ij}-\hat p_{ji})^2.
\]
When \(\delta_{ij}>0\), this term gives the seller an incentive
to align its sales declaration with the buyer's purchase
declaration, which need not equal the true transaction value.
If the seller also faces an internal-consistency check, changes
in its sales declaration may affect its own purchase declarations
and, through its suppliers' discrepancy penalties, propagate
further upstream. This channel reflects the role of buyer records
as third-party information emphasized by \citet{pomeranz2015},
who documents enforcement spillovers to suppliers.

Final-customer sales are different. A final consumer does not
submit a VAT purchase report, so the terminal link has no
buyer-side cross-check in the baseline. Consumer receipt
incentives, as studied by \citet{naritomi2019}, can introduce
third-party verification at this margin. For a final-consumer
link \(i\to c\), if consumer verification reveals the true sale,
one reduced-form representation is an additional payoff term
\[
-\chi_{ic}(\hat s_{ic}-s_{ic})^2,
\qquad \chi_{ic}\ge0.
\]
This is equivalent to increasing the effective sales-side
enforcement coefficient on the final link from \(\beta_{ic}\)
to \(\beta_{ic}+\chi_{ic}\). The resulting reporting adjustments
may propagate upstream through the same consistency and
invoice-matching channels.

\subsubsection*{Local Targeting}

The global targeting problem characterizes the optimal
enforcement vector. In applications, the authority may
also want to compare small feasible reforms around a
given status quo. Fix a feasible enforcement vector
$\theta$ satisfying Assumption~\ref{ass:strict-penalties},
and suppose that $K$ is continuously differentiable in
a neighborhood of $\theta$.

Write $W(\theta):=R(\theta)-K(\theta)$. For each scalar
enforcement instrument $z$, define the local net
targeting statistic
\[
\mathcal S_z(\theta)
:=
\frac{\partial W(\theta)}{\partial z}
=
\tau h^\top Q(\theta)^{-1}u_z(\theta)
-
\frac{\partial K(\theta)}{\partial z}.
\]
This statistic measures the marginal gain in declared
VAT revenue net of enforcement costs, accounting for
reporting adjustments within firms and propagation
across the network.

By differentiability, a strict ordering
$\mathcal S_z(\theta)>\mathcal S_{z'}(\theta)$ implies
the same ordering of net gains from sufficiently small,
equal-sized feasible increases in the two instruments.
The comparison concerns increases in the specified
units of the instruments, rather than necessarily equal
expenditures. A higher value identifies the better
reform, but does not imply that either improves on the
status quo. Equal values leave the ranking unresolved
at first order.

If marginal enforcement costs at $\theta$ are identical
across the instruments being compared, the ranking by
$\mathcal S_z(\theta)$ is equivalent to the ranking by
the marginal revenue component
\[
\mathcal T_z(\theta)
:=
\frac{\partial R(\theta)}{\partial z}.
\]
\paragraph{Consistency monitoring.}
I now specialize the targeting formula to firm-level
consistency monitoring. I first consider the marginal
revenue effect
$\mathcal T_{\phi_i}(\theta)
:=\partial R(\theta)/\partial\phi_i$.
This gives the same ranking as marginal net returns
when marginal monitoring costs at $\theta$ are identical
across the firms being compared.

For each targetable firm $i$, let $a_i\in\mathbb R^d$
denote the vector that selects firm $i$'s internal
reporting residual from the global report vector:
\[
a_i^\top\hat x^*
=
r_i^*
=
\sum_{\ell\in D_i}\hat s^*_{i\ell}
-
\rho_i\sum_{j\in U_i}\hat p^*_{ij}.
\]
Thus $a_i$ has entry $1$ on each sales coordinate of
firm $i$, entry $-\rho_i$ on each purchase coordinate
of firm $i$, and zero elsewhere. Define
\[
M_i(\theta)
:=
h^\top Q(\theta)^{-1}a_i.
\]
Holding $\theta$ and $x$ fixed, $M_i(\theta)$ measures
the marginal response of aggregate declared value added
to the scalar perturbation $t$ in the auxiliary system
\[
Q(\theta)\hat x=b(\theta,x)+t a_i.
\]
Increasing consistency monitoring generates the
first-order-condition perturbation $-2r_i^*a_i$,
evaluated at the current declarations. Its marginal
effect therefore combines the local residual
$-2r_i^*$ with the network multiplier $M_i(\theta)$.

Define firm $i$'s direct tax gap by
\[
G_i(\hat x^*(\theta))
:=
\tau\bigl(v_i-\hat v_i^*(\theta)\bigr).
\]

\begin{proposition}[Consistency monitoring and ranking reversal]
\label{prop:ranking-reversal}
Fix an enforcement vector $\theta$ satisfying
Assumption~\ref{ass:strict-penalties}, and let
$\hat x^*(\theta)$ denote the unique equilibrium.
For each targetable firm $i$, the marginal revenue value
of consistency monitoring is
\[
\mathcal T_{\phi_i}(\theta)
=
-2\tau r_i^*M_i(\theta).
\]

Consider two targetable firms $a$ and $b$ with
\[
G_a(\hat x^*(\theta))>G_b(\hat x^*(\theta)).
\]
Suppose that $r_a^*,r_b^*<0$ and
$M_a(\theta),M_b(\theta)>0$. Then
\[
\mathcal T_{\phi_b}(\theta)>
\mathcal T_{\phi_a}(\theta)
\quad\Longleftrightarrow\quad
|r_b^*|M_b(\theta)>|r_a^*|M_a(\theta).
\]
Thus the marginal-revenue ranking reverses the direct
tax-gap ranking if and only if the latter inequality holds.
\end{proposition}

The tax gap measures the difference between a firm's
true and declared VAT liabilities. Its marginal
enforcement value depends on both its consistency
residual and the multiplier $M_i(\theta)$, which includes
the firm's own reporting response and upstream
adjustments. A reversal relative to tax gaps can
therefore reflect differences in local incentives,
within-firm responses, or upstream effects.
The example in Section~\ref{subsec:numerical-examples}
further shows that unequal upstream revenue losses
can reverse a ranking based on direct marginal returns.

For small, equal-sized feasible increases in consistency
monitoring, the relevant marginal net return is
\[
\mathcal S_{\phi_i}(\theta)
=
-2\tau r_i^*M_i(\theta)
-
\frac{\partial K(\theta)}{\partial\phi_i}.
\]
Given the network structure and $(\tau,\theta,\rho)$,
the residual $r_i^*$ can be computed from firm $i$'s
sales and purchase declarations, and $M_i(\theta)$
from the network and enforcement coefficients.
Together with marginal enforcement costs, these
objects determine the marginal net return without
separately recovering $x$. 

\subsection{Numerical Example}
\label{subsec:numerical-examples}

Upstream effects can reverse direct marginal-return rankings.
I compare small, equal-sized feasible increases in $\phi_2$
and $\phi_3$, changing only one firm's consistency monitoring
at a time. All other enforcement coefficients and primitives
remain fixed.

In Figure~\ref{fig:spillover-ranking-reversal}, source firm $1$ has no
consistency-monitoring instrument and $c$ is a final consumer. Set
$\tau=0.20$,
$\alpha_{21}=\alpha_{31}=\beta_{2c}=\beta_{3c}=1$,
$\phi_2=0.10$, and $\phi_3=0.20$; the transactions imply
$\rho_2=\rho_3=2$. The fixed upstream coefficients are
$(\beta_{12},\delta_{12})=(0.10,0.90)$ and
$(\beta_{13},\delta_{13})=(0.90,0.10)$.\footnote{
The unique unrestricted equilibrium has
$(\hat s_{12}^*,\hat p_{21}^*)=(99.954,100.060)$,
$(\hat s_{13}^*,\hat p_{31}^*)=(99.904,100.040)$, and
$(\hat s_{2c}^*,\hat s_{3c}^*)=(199.920,199.930)$.
The consistency residuals are $r_2^*=-0.20$ and $r_3^*=-0.15$;
the multipliers are $M_2=0.40$ and $M_3=0.70$.
All values are exact. Sales lie strictly between zero and true sales,
and purchases lie strictly between zero and $\bar p=101$.
Thus the equilibrium satisfies the reporting bounds, which remain
satisfied for sufficiently small changes in monitoring.
}

\begin{center}
\begin{minipage}{\linewidth}
\captionsetup{font=small,skip=5pt,hypcap=false}
\centering

\begin{tikzpicture}[
    >=Latex,
    font=\small,
    firm/.style={
        circle,
        draw,
        minimum size=8mm,
        inner sep=0pt
    },
    selected/.style={
        firm,
        double,
        double distance=1pt
    },
    consumer/.style={
        rectangle,
        draw,
        minimum size=8mm,
        inner sep=2pt
    },
    value/.style={
        fill=white,
        inner sep=2pt
    }
]
\node[firm]     (f1) at (0,0)        {$1$};
\node[firm]     (f2) at (3.75,0.85)  {$2$};
\node[selected] (f3) at (3.75,-0.85) {$3$};
\node[consumer] (c)  at (7.5,0)      {$c$};

\node[above=4pt] at (f2.north) {$\phi_2=0.10$};
\node[below=4pt] at (f3.south) {$\phi_3=0.20$};

\draw[->] (f1) -- node[value,above] {$100$} (f2);
\draw[->] (f1) -- node[value,below] {$100$} (f3);
\draw[->] (f2) -- node[value,above] {$200$} (c);
\draw[->] (f3) -- node[value,below] {$200$} (c);
\end{tikzpicture}

\captionof{figure}{Supply network. Edge labels give true sales;
the double circle marks the firm with the larger aggregate
marginal revenue return to consistency monitoring.}
\label{fig:spillover-ranking-reversal}

\medskip
\small
\begin{tabular*}{\linewidth}{@{\extracolsep{\fill}}lrrrr@{}}
\toprule
Target & Own tax gap
       & \multicolumn{3}{c}{Marginal revenue return}\\
\cmidrule(l){3-5}
       & $G_i$ & Direct & Upstream & Aggregate\\
\midrule
Firm $2$ & $\mathbf{0.028}$ & $\mathbf{0.080}$
         & $-0.048$ & $0.032$\\
Firm $3$ & $0.022$ & $0.045$
         & $-0.003$ & $\mathbf{0.042}$\\
\bottomrule
\end{tabular*}

\captionof{table}{Own tax gaps and VAT revenue derivatives
with respect to $\phi_i$: direct at the targeted firm,
upstream at firm $1$, and aggregate.
Bold marks the larger tax gap and the larger direct
and aggregate returns. All values are exact.}
\label{tab:spillover-ranking-reversal}

\end{minipage}
\end{center}

Firm $2$ has the larger tax gap and direct return, but its larger
upstream loss makes firm $3$ the better aggregate target.
In this example, increasing consistency monitoring raises the
targeted firm's sales declaration and lowers its purchase report.
The source responds to the lower purchase report by reducing its
corresponding sales declaration, offsetting part of the direct
revenue gain. The source's response to a buyer's purchase report
has slope $\delta_{1i}/(\beta_{1i}+\delta_{1i})$, equal to $0.90$
for firm $2$ and $0.10$ for firm $3$.
Despite identical unweighted network positions, transactions,
and productivity, the firms have different direct returns
because of baseline monitoring; their upstream verification
environments generate the losses that reverse the ranking.

For small, equal-sized feasible increases in $\phi_i$, equal
marginal costs make revenue and net-return rankings coincide;
neither intervention need yield positive net gains.
For equally costly small increases with unequal positive
marginal costs, the relevant comparison is aggregate marginal
revenue per unit of marginal cost,
$\mathcal T_{\phi_i}(\theta)/
[\partial K(\theta)/\partial\phi_i]$.

\section{Conclusion}
\label{sec:conclusion}

This paper studies VAT reporting and enforcement on a
directed acyclic supply network. Firms choose declared
purchases and sales, facing penalties for misreporting,
invoice discrepancies, and within-firm inconsistency.
The reporting game has a unique equilibrium characterized
by a linear system. The inverse of its coefficient matrix
admits a finite path representation that separates reporting
adjustments within directly affected firms from responses
propagated through upstream trading relationships.

The relevant object for local enforcement targeting is
the marginal change in declared VAT revenue, net of
marginal enforcement costs. This ranking need not coincide
with a ranking by firms' direct tax gaps. For consistency
monitoring, the marginal revenue value decomposes into
a reporting residual and a network multiplier.
The numerical example shows that upstream effects can
reverse both the tax-gap ranking and the ranking of direct
marginal revenue returns. A firm with a smaller tax gap
and a smaller direct return becomes the preferred target
in terms of aggregate marginal revenue because monitoring
generates a smaller upstream revenue loss. The example
thus illustrates why targeting must account for both
the initial reporting response and its effects on
trading partners.

\singlespacing
\setlength\bibsep{0pt}

\clearpage

\onehalfspacing

\clearpage

\clearpage
\appendix

\refstepcounter{section}
\section*{Appendix \thesection}
\label{sec:appendixA}
\addcontentsline{toc}{section}{Appendix \thesection}

This appendix provides a common microfoundation for the penalty terms in the payoff function. Each penalty reflects a misreporting deviation $\Delta$, where the probability of detection increases linearly in $\vert\Delta\vert$ and the penalty if caught is proportional to $\vert\Delta\vert$. Then, the expected cost of misreporting is:
\[
\mathbb{E}[\text{Penalty}]=\lambda \, \vert \Delta\vert \cdot \kappa \, \vert\Delta\vert=\lambda\kappa\,\Delta^2.
\]
When a firm or link is fixed by context, I suppress its subscript on deviation symbols: e.g., I write $\Delta$ for the firm-level deviation (otherwise $\Delta_i$) and for link-level deviations (otherwise $\Delta_{ij}$). Structural parameters retain their indices ($\alpha_{ij},\beta_{ij},\delta_{ij},\phi_i$). Each type of misreporting corresponds to a specific deviation $\Delta$, as described below.

The conditional penalty coefficient can be decomposed
further. If one unit of the reporting irregularity $\Delta$ corresponds to
$\tau\eta$ units of detected evaded VAT, and the fine is a fraction
$f$ of detected evaded VAT, then the penalty conditional on detection is
$f\tau\eta|\Delta|$. The expected penalty is therefore
\[
\lambda|\Delta|\cdot f\tau\eta|\Delta|
=
\lambda f\tau\eta\,\Delta^2.
\]
Thus the reduced-form coefficient $\lambda\kappa$ can be interpreted as
$\lambda f\tau\eta$. In particular, a change in the fine rate scales
the affected enforcement coefficient, holding detection technology and the
conversion factor fixed.

Accordingly, the coefficients $\alpha_{ij}$, $\beta_{ij}$, $\delta_{ij}$, and
$\phi_i$ should be interpreted as reduced-form expected audit-penalty
coefficients; they may incorporate detection sensitivity, fine rates,
the VAT rate, and channel-specific mappings from reporting irregularities to
detected evaded tax.

\subsection*{A.1 Misreporting of True Values }
\subsubsection*{(a) Sales}
A firm declares $\hat{s}_{ij}$ instead of the true sale $s_{ij}$. The deviation is 
\[
\Delta = s_{ij} - \hat{s}_{ij}.
\]
With detection probability $\lambda_{ij}^{(s)}\vert\Delta\vert$ and penalty $\kappa_{ij}^{(s)}\vert\Delta\vert$ the expected penalty is
\[
\beta_{ij}(s_{ij}-\hat{s}_{ij})^2, \text{with } \beta_{ij}=\lambda_{ij}^{(s)}\kappa_{ij}^{(s)}. 
\]
\subsubsection*{(b) Purchases}
Analogously, a firm that declares $\hat{p}_{ik}$ instead of the true purchase value $p_{ik}$ faces an expected penalty
\[
\alpha_{ik}(p_{ik}-\hat{p}_{ik})^2\text{, with }\alpha_{ik}=\lambda_{ik}^{(p)}\kappa_{ik}^{(p)}. 
\]
\subsection*{A.2 Sales-Purchases Discrepancies Across Firms}

For each firm-to-firm link $(i\to j)\in L^B$ the seller issues the tax invoice, and the buyer’s purchase entry is based on that invoice (same invoice number and amount). 
Accordingly, I assign the cross-check penalty to the seller’s declaration: a mismatch between the seller’s reported sale and the buyer’s corresponding purchase is penalized by $\delta_{ij}(\hat s_{ij}-\hat p_{ji})^2$. 
Firm $i$ declares a sale $\hat{s}_{ij}$, while firm $j$ declares a purchase $\hat{p}_{ji}$. The deviation is:
\[
\Delta=\hat{s}_{ij}-\hat{p}_{ji}.
\]
The expected penalty is:
\[
\delta_{ij}(\hat{s}_{ij}-\hat{p}_{ji})^2,\ \text{with}\ \delta_{ij}=\lambda_{ij}^{(d)}\kappa_{ij}^{(d)}.
\]
Terminal final-consumer links have no buyer-side VAT report and therefore do
not enter this discrepancy term.

\subsection*{A.3 Internal Consistency Within a Firm}

Firms may declare sales and purchases that, although individually plausible, are jointly inconsistent with expected production behavior. I model a proportionality check using the firm-specific coefficient $\rho_i$ (defined above). The authority expects the sum of declared sales to align with $\rho_i$ times the sum of declared purchases. The deviation is
\[
\Delta\;=\; \sum_{j\in D_i}\hat s_{ij}\;-\;\rho_i\!\!\sum_{k\in U_i}\hat p_{ik}.
\]
Assuming the detection probability and the sanction upon detection are each linear in $|\Delta|$, the expected penalty is quadratic:
\[
\phi_i\,\Delta^{\,2}
\;=\;
\phi_i\Big(\sum_{j\in D_i}\hat s_{ij}-\rho_i\sum_{k\in U_i}\hat p_{ik}\Big)^2,
\qquad
\phi_i=\lambda_i^{(c)}\kappa_i^{(c)}.
\]

\clearpage

\refstepcounter{section}
\section*{Appendix \thesection}
\label{sec:appendixB}
\addcontentsline{toc}{section}{Appendix \thesection}

For the proofs below, I extend the discrepancy coefficients to all
sales links by defining, for each $i\in N$ and $j\in D_i$,
\[
\delta^B_{ij}:=
\begin{cases}
\delta_{ij}, & j\in D_i^B,\\
0, & j\in D_i\setminus D_i^B.
\end{cases}
\]
This convention allows us to treat sales to VAT firms and final
consumers within the same matrix expressions.

\begin{proof}[Proof of \Cref{lem:positive-definite-hessian}]

I start by deriving the quadratic-form representation of the payoff function
in firm \(i\)'s own declaration vector \(\hat x_i\). I write
\[
\Pi_i(\hat{x};x,\theta)
=
\tilde{b}_i^\top \hat{x}_i
-
\hat{x}_i^\top Q_i\,\hat{x}_i
+
C_i,
\]
where \(\tilde b_i\) and \(C_i\) are understood to be constant with respect to
\(\hat x_i\) (although they may depend on \(\hat x_{-i}\), \(x\), and
\(\theta\)).

\subsubsection*{Step 1: Expand each block}

\noindent\textbf{(a) Tax term.}
\begin{align*}
\tau\big(v_i-\hat{v}_i\big)
&= \tau\big((s_i^\top\mathbf{1}-p_i^\top\mathbf{1})- ((\hat{s}_i^\top\mathbf{1}-\hat{p}_i^\top\mathbf{1}))\big) \\
&= \underbrace{\tau(s_i^\top\mathbf{1}-p_i^\top\mathbf{1})}_{=:~C_i^{(\mathrm{tax})}}
\;+\;
\underbrace{\tau\,\hat{p}_i^\top\mathbf{1} - \tau\,\hat{s}_i^\top\mathbf{1}}_{=:~\tilde{b}_i^{(\mathrm{tax})\top}\hat{x}_i}.
\end{align*}
Thus
\[
C_i^{(\mathrm{tax})}=\tau(s_i^\top\mathbf{1}-p_i^\top\mathbf{1}),\qquad
\tilde{b}_i^{(\mathrm{tax})}=
\begin{bmatrix}
\;\tau\,\mathbf{1}_{|U_i|}\\[2pt]
-\tau\,\mathbf{1}_{|D_i|}
\end{bmatrix},
\qquad Q_i^{(\mathrm{tax})}=0.
\]

\noindent\textbf{(b) Concealment penalties.} For \(j\in U_i\),
\[
-\alpha_{ij}(p_{ij}-\hat{p}_{ij})^2
= -\alpha_{ij}p_{ij}^2 \;+\; 2\alpha_{ij}p_{ij}\hat{p}_{ij} \;-\; \alpha_{ij}\hat{p}_{ij}^2,
\]
and for \(j\in D_i\),
\[
-\beta_{ij}(s_{ij}-\hat{s}_{ij})^2
= -\beta_{ij}s_{ij}^2 \;+\; 2\beta_{ij}s_{ij}\hat{s}_{ij} \;-\; \beta_{ij}\hat{s}_{ij}^2.
\]
Hence
\[
C_i^{(\mathrm{conceal})} = -\sum_{j\in U_i}\alpha_{ij}p_{ij}^2 \;-\; \sum_{j\in D_i}\beta_{ij}s_{ij}^2,
\]
\[
\tilde{b}_i^{(\mathrm{conceal})} =
\begin{bmatrix}
(2\alpha_{ij}p_{ij})_{j\in U_i}\\[2pt]
(2\beta_{ij}s_{ij})_{j\in D_i}
\end{bmatrix},
\qquad
Q_i^{(\mathrm{conceal})} =
\begin{bmatrix}
\operatorname{diag}(\alpha_{ij})_{j\in U_i} & 0\\
0 & \operatorname{diag}(\beta_{ij})_{j\in D_i}
\end{bmatrix}.
\]

\noindent\textbf{(c) Discrepancy penalties with downstream VAT-firm customers.}
For \(j\in D_i^B\),
\[
-\delta_{ij}(\hat{s}_{ij}-\hat{p}_{ji})^2
= -\delta_{ij}\hat{p}_{ji}^2 \;+\; 2\delta_{ij}\hat{p}_{ji}\hat{s}_{ij} \;-\; \delta_{ij}\hat{s}_{ij}^2.
\]
From firm \(i\)'s perspective, \(\hat{p}_{ji}\) is chosen by the downstream VAT-firm customer \(j\), so it is treated as fixed in \(\Pi_i\). Final-consumer links do not enter this term. Define
\[
m_{ij}
:=
\begin{cases}
\delta_{ij}\hat p_{ji}, & \text{if } j\in D_i^B,\\
0, & \text{if } j\notin D_i^B.
\end{cases}
\]
Thus
\[
C_i^{(\mathrm{disc})} \;=\; - \sum_{j\in D_i^B}\delta_{ij}\hat{p}_{ji}^2,
\qquad
\tilde{b}_i^{(\mathrm{disc})} \;=\;
\begin{bmatrix}
\mathbf{0}_{|U_i|}\\[2pt]
(2m_{ij})_{j\in D_i}
\end{bmatrix},
\qquad
Q_i^{(\mathrm{disc})} \;=\;
\begin{bmatrix}
0 & 0\\
0 & \operatorname{diag}(\delta^B_{ij})_{j\in D_i}
\end{bmatrix}.
\]

\noindent\textbf{(d) Internal consistency penalty.}
\[
-\phi_i\left(\hat{s}_i^\top \mathbf{1}_{|D_i|} \;-\; \rho_i\, \hat{p}_i^\top \mathbf{1}_{|U_i|}\right)^2.
\]
Let
\[
w_i :=
\begin{bmatrix}
-\rho_i\,\mathbf{1}_{|U_i|}\\[2pt]
\;\;\mathbf{1}_{|D_i|}
\end{bmatrix}
\in\mathbb{R}^{|U_i|+|D_i|}.
\]
Then I can write the term as \(-\phi_i (w_i^\top \hat{x}_i)^2=-\phi_i (w_i^\top \hat{x}_i)(w_i^\top \hat{x}_i)\). Since \(w_i^\top \hat x_i\) is a scalar, \((w_i^\top \hat x_i)^2
=
\hat x_i^\top w_iw_i^\top \hat x_i.\) Hence \(-\phi_i(w_i^\top \hat x_i)^2
=
-\hat x_i^\top(\phi_i w_iw_i^\top)\hat x_i.\) Therefore,
 \[
C_i^{(\mathrm{cons})}=0,\qquad \tilde{b}_i^{(\mathrm{cons})}=0,\qquad Q_i^{(\mathrm{cons})}=\phi_i\, w_i w_i^\top.
\]

\subsubsection*{Step 2: Collect terms}

\noindent\textbf{Constant term.}
\[
C_i \;=\; \tau(s_i^\top\mathbf{1}-p_i^\top\mathbf{1})
\;-\; \sum_{j\in U_i}\alpha_{ij}p_{ij}^2
\;-\; \sum_{j\in D_i}\beta_{ij}s_{ij}^2
\;-\; \sum_{j\in D_i^B}\delta_{ij}\hat{p}_{ji}^2.
\]

\noindent\textbf{Linear term.}
\[
\tilde{b}_i \;=\;
\underbrace{\begin{bmatrix}\tau\,\mathbf{1}_{|U_i|}\\ -\tau\,\mathbf{1}_{|D_i|}\end{bmatrix}}_{\text{tax}}
\;+\;
\underbrace{\begin{bmatrix}(2\alpha_{ij}p_{ij})_{j\in U_i}\\ (2\beta_{ij}s_{ij})_{j\in D_i}\end{bmatrix}}_{\text{concealment}}
\;+\;
\underbrace{\begin{bmatrix}\mathbf{0}_{|U_i|}\\ (2m_{ij})_{j\in D_i}\end{bmatrix}}_{\text{discrepancy (seller side)}}.
\]

\noindent\textbf{Quadratic matrix.} (purchase block first, sales block second)
\[
Q_i \;=\;
\begin{bmatrix}
\operatorname{diag}\big(\alpha_{ij}\big)_{j\in U_i} & 0\\
0 & \operatorname{diag}\big(\beta_{ij}+\delta^B_{ij}\big)_{j\in D_i}
\end{bmatrix}
\;+\; \phi_i\, w_i w_i^\top,
\quad
w_i=\begin{bmatrix}-\rho_i\mathbf{1}_{|U_i|}\\ \mathbf{1}_{|D_i|}\end{bmatrix}.
\]

Therefore, as a function of \(\hat{x}_i\),
\[
\Pi_i(\hat{x};x,\theta) \;=\; \tilde{b}_i^\top \hat{x}_i \;-\; \hat{x}_i^\top Q_i\,\hat{x}_i \;+\; C_i.
\]

The gradient and Hessian in own variables \(\hat{x}_i\) are
\[
\nabla_{\hat{x}_i}\Pi_i(\hat{x};x,\theta) \;=\; \tilde{b}_i \;-\; 2 Q_i\,\hat{x}_i,
\qquad
\nabla^2_{\hat{x}_i}\Pi_i(\hat{x};x,\theta) \;=\; -\,2 Q_i.
\]
The diagonal part of \(Q_i\) has strictly positive entries \(\alpha_{ij}\) on purchases and \(\beta_{ij}+\delta^B_{ij}\) on sales. Since \(\alpha_{ij}>0\), \(\beta_{ij}>0\), and \(\delta^B_{ij}\ge0\), this diagonal matrix is positive definite. Adding \(\phi_i w_i w_i^\top \succeq 0\) preserves positive definiteness, so \(Q_i \succ 0\) and \(\nabla^2_{\hat{x}_i}\Pi_i(\hat{x};x,\theta)\prec 0\).
\end{proof}

\begin{proof}[Proof of \Cref{prop:uniqueness}]

I show in the proof of \Cref{lem:positive-definite-hessian} in Appendix B
that, for each fixed profile $\hat x_{-i}$, the payoff function
$\Pi_i(\hat{x};x,\theta)$ can be written as a quadratic function in
$\hat{x}_i$:
\[
\Pi_i(\hat{x};x,\theta)
=
\tilde{b}_i(\hat x_{-i};x,\theta)^\top \hat{x}_i
-
\hat{x}_i^\top Q_i\,\hat{x}_i
+
C_i(\hat x_{-i};x,\theta).
\]
Here $\tilde b_i(\hat x_{-i};x,\theta)$ and
$C_i(\hat x_{-i};x,\theta)$ do not depend on $\hat x_i$, and $Q_i$ is
given by
\[
Q_i =
\begin{bmatrix}
\operatorname{diag}\big(\alpha_{ij}\big)_{j\in U_i} & 0\\
0 & \operatorname{diag}\big(\beta_{ij}+\delta^B_{ij}\big)_{j\in D_i}
\end{bmatrix}
+
\phi_i\, w_i w_i^\top,
\qquad
w_i=
\begin{bmatrix}
-\rho_i\mathbf{1}_{|U_i|}\\
\mathbf{1}_{|D_i|}
\end{bmatrix}.
\]
Thus, for each fixed $\hat x_{-i}$,
\[
\nabla_{\hat{x}_i}\Pi_i(\hat{x};x,\theta)
=
\tilde{b}_i(\hat x_{-i};x,\theta)
-
2 Q_i\,\hat{x}_i,
\qquad
\nabla^2_{\hat{x}_i}\Pi_i(\hat{x};x,\theta)
=
-2Q_i.
\]

Define
\[
F_i(\hat x):=\nabla_{\hat x_i}\Pi_i(\hat x;x,\theta),
\qquad
F(\hat x,x,\theta):=
\begin{bmatrix}
F_1(\hat x)\\
\vdots\\
F_n(\hat x)
\end{bmatrix}.
\]
The preceding display shows that $F_i$ is affine in $\hat x_i$, holding
$\hat x_{-i}$ fixed. It remains to show that $F_i$ is affine in the full
declaration profile $\hat x$. This follows from the payoff structure. The
only terms in $\Pi_i$ that involve other firms' declarations are the
buyer--seller discrepancy terms \(-\delta_{ij}(\hat s_{ij}-\hat p_{ji})^2 .\) Differentiating such a term with respect to firm $i$'s own declaration
$\hat s_{ij}$ gives \(-2\delta_{ij}\hat s_{ij}+2\delta_{ij}\hat p_{ji}.\)

Thus other firms' declarations enter $F_i$ only linearly. Therefore each
$F_i$ is affine in the full declaration profile $\hat x$. Hence the stacked
map $F$ can be written as
\[
F(\hat x,x,\theta)=b(\theta,x)-Q\hat x,
\]
for some matrix $Q\in\mathbb R^{d\times d}$ and vector
$b(\theta,x)\in\mathbb R^d$. Moreover,
\[
Q=-D_{\hat x}F(\hat x,x,\theta),
\qquad
Q_{ij}
=
-\frac{\partial^2 \Pi_i(\hat x;x,\theta)}
{\partial \hat x_i\,\partial \hat x_j}.
\]
In particular, from \Cref{lem:positive-definite-hessian},
\[
Q_{ii}
=
-\frac{\partial^2 \Pi_i(\hat x;x,\theta)}
{\partial \hat x_i^2}
=
2Q_i.
\]

By assumption, the firm-to-firm supply network is a directed acyclic graph and
agents are indexed according to a topological ordering: if
$(j\to i)\in L^B$, then $j<i$.

From the definition
\[
Q_{ij}:=-\frac{\partial^2 \Pi_i(\hat x;x,\theta)}
{\partial \hat x_i\,\partial \hat x_j},
\]
and the payoff structure in $\Pi_i(\hat x;x,\theta)$, I have that
$Q_{ij}\neq 0$ only if $j\in D_i^B$, that is, only if $(i\to j)$ is a
firm-to-firm link. In that case, firm $i$'s objective depends on firm
$j$'s purchase declaration $\hat p_{ji}$ through the discrepancy term \(-\delta_{ij}(\hat s_{ij}-\hat p_{ji})^2.\)

In the fixed topological order, $j>i$ whenever $(i\to j)\in L^B$, and if
$j\notin D_i^B\cup\{i\}$, then $Q_{ij}=0$. Terminal final-consumer links
do not generate buyer-side purchase reports and hence do not create
off-diagonal blocks. Therefore, all nonzero off-diagonal blocks $Q_{ij}$
with $i\neq j$ occur strictly above the main diagonal.

Under this ordering, $Q$ takes the block upper--triangular form
\[
Q =
\begin{bmatrix}
Q_{11} & Q_{12} & Q_{13} & \cdots & Q_{1n} \\
0   & Q_{22} & Q_{23} & \cdots & Q_{2n} \\
0   & 0   & Q_{33} & \cdots & Q_{3n} \\
\vdots & \vdots & \vdots & \ddots & \vdots \\
0   & 0   & 0   & \cdots & Q_{nn}
\end{bmatrix},
\]
where each diagonal block $Q_{ii}$ equals $2Q_i$ from
\Cref{lem:positive-definite-hessian} and satisfies $Q_{ii}\succ 0$.

Since $Q$ is block upper--triangular, its determinant equals the product of
the determinants of its diagonal blocks:
\[
\det(Q) = \prod_{i\in N} \det(Q_{ii}).
\]
Each $Q_{ii}\succ 0$ implies $\det(Q_{ii})>0$, hence $\det(Q)>0$.
Therefore, $Q$ is invertible.

The vector $b(\theta,x)\in\mathbb R^d$ collects the terms in the
first-order conditions that are independent of the declaration profile
$\hat x$. Under the ordering \(\hat x_i=(\hat p_i^\top,\hat s_i^\top)^\top,\) this vector is obtained by stacking, across firms, the entries \(\left(\tau+2\alpha_{ij}p_{ij}\right)_{j\in U_i}\) and \(\left(-\tau+2\beta_{ij}s_{ij}\right)_{j\in D_i}.\)

The VAT term contributes $\tau$ to each purchase-reporting first-order
condition and $-\tau$ to each sales-reporting first-order condition, while
the own-reporting penalties contribute $2\alpha_{ij}p_{ij}$ and
$2\beta_{ij}s_{ij}$. The discrepancy and consistency terms contain only
declaration variables and therefore contribute to $Q$, not to
$b(\theta,x)$.

The Nash equilibrium condition \(F(\hat{x},x,\theta) = b(\theta,x)-Q\hat{x} = 0\)
then has the unique solution \(
\hat{x}^* = Q^{-1}b(\theta,x).\)
This completes the proof.
\end{proof}

\begin{proof}[Proof of \Cref{prop:admissible-equilibrium}]

Let $s=(s_{ij})_{(i,j)\in L}$ denote true sales and fix $\bar p>0$.
For each firm $i$, define
\[
\mathcal X_i(\bar p)
:= \Bigg(\prod_{k\in U_i}[0,\bar p]\Bigg)
   \times
   \Bigg(\prod_{j\in D_i}[0,s_{ij}]\Bigg),
\text{ and let }
\mathcal X(\bar p):=\prod_{i\in N}\mathcal X_i(\bar p).
\]
I will show that, for suitable choices of
$\bar p$, $\underline\beta$, $\overline\delta$, and $\overline\phi$,
\[
\hat x\in\mathcal X(\bar p)
\quad\Longrightarrow\quad
\operatorname{br}_i(\hat x_{-i})\in\mathcal X_i(\bar p)
\quad\text{for every }i.
\]
Thus the unconstrained best-response map sends $\mathcal X(\bar p)$ into itself.

Since the payoff is quadratic and strictly concave in $\hat x_i$ by  \cref{lem:positive-definite-hessian}, the best response is unique and given by  linear first-order conditions (stated below). Hence, the unconstrained best-response map is continuous.

\smallskip

Write $S_i:=\sum_{\ell\in D_{i}} s_{i\ell}$. For notational convenience, define
\[
m_{i\ell}
:=
\begin{cases}
\delta_{i\ell}\hat p_{\ell i}, & \text{if } \ell\in D_i^B,\\
0, & \text{if } \ell\notin D_i^B.
\end{cases}
\]
Thus $m_{i\ell}$ is zero on final-consumer links.
The first-order conditions are given by
\begin{align}
\hat p_{ij}
&=
\frac{
\tau+2\alpha_{ij}p_{ij}
+2\phi_i\rho_i\sum_{\ell\in D_i}\hat s_{i\ell}
-2\phi_i\rho_i^2\sum_{k\in U_i\setminus\{j\}}\hat p_{ik}
}{
2\alpha_{ij}+2\phi_i\rho_i^2
},
\qquad j\in U_i,
\label{eq:BRp}
\\[4pt]
\hat s_{i\ell}
&=
\frac{
-\tau
+2\beta_{i\ell}s_{i\ell}
+2m_{i\ell}
-2\phi_i\sum_{r\in D_i\setminus\{\ell\}}\hat s_{ir}
+2\phi_i\rho_i\sum_{k\in U_i}\hat p_{ik}
}{
2\beta_{i\ell}
+2\delta^B_{i\ell}
+2\phi_i
},
\qquad \ell\in D_i.
\label{eq:BRs}
\end{align}

\smallskip
Fix rivals' declarations in the proposed box.
Using \eqref{eq:BRp}--\eqref{eq:BRs}, I derive four
sufficient inequalities ensuring that each
own-coordinate payoff derivative is nonnegative
on its lower boundary and nonpositive on its upper
boundary. I then show that these inequalities imply
$\operatorname{br}_i(\hat x_{-i})\in\mathcal X_i(\bar p)$
for every firm $i$.

\emph{Purchases, lower bound $\hat p_{ij}\ge0$.}
From \eqref{eq:BRp}, $\hat p_{ij}$ is minimized when $\sum_{\ell\in D_i}\hat s_{i\ell }=0$ and $\sum_{k \in U_i \setminus\{j\}}\hat p_{ik}=(|U_{i}|-1)\bar p$, yielding
\[
\hat p_{ij}\ \ge\ \frac{\ \tau+2\alpha_{ij}p_{ij}-2\phi_i\rho_i^2(|U_{i}|-1)\bar p\ }{\,2\alpha_{ij}+2\phi_i\rho_i^2\,}.
\]
Hence $\hat p_{ij}\ge0$ holds whenever
\[
\tau+2\alpha_{ij}p_{ij}\ \ge\ 2\phi_i\rho_i^2(|U_{i}|-1)\bar p\qquad\forall i\in N,\ j\in U_i. \tag{P$\downarrow$}
\]

\emph{Purchases, upper bound $\hat p_{ij}\le\bar p$.}
From \eqref{eq:BRp}, $\hat p_{ij}$ is maximized when $\sum_{\ell \in D_i}\hat s_{i\ell}=S_i$ and $\sum_{k \in U_i \setminus \{j\}}\hat p_{ik}=0$, giving
\[
\hat p_{ij}\ \le\ \frac{\ \tau+2\alpha_{ij}p_{ij}+2\phi_i\rho_i S_i\ }{\,2\alpha_{ij}+2\phi_i\rho_i^2\,}.
\]
Thus it suffices to choose
\[
\bar p\ \ge\ p_{ij}+\frac{\tau+2\phi_i\rho_i S_i}{2\alpha_{ij}}
\qquad\forall i\in N,\ j\in U_i. \tag{P$\uparrow$}
\]

\emph{Sales, lower bound $\hat s_{i\ell}\ge0$.}
From \eqref{eq:BRs}, $\hat s_{i\ell}$ is minimized when $m_{i\ell}=0$, $\sum_{k \in U_i}\hat p_{ik}=0$, and
$\sum_{r \in D_i \setminus\{l\}}\hat{s}_{ir}=\sum_{r \in D_i \setminus\{l\}} s_{ir}$, yielding
\[
\hat s_{i\ell}\ \ge\ \frac{\ -\tau+2\beta_{i\ell}s_{i\ell}-2\phi_i\sum_{r\in D_{i}\setminus\{\ell\}} s_{ir}\ }{\,2\beta_{i\ell}+2\delta^B_{i\ell}+2\phi_i\,}.
\]
Hence $\hat s_{i\ell}\ge0$ holds whenever
\[
2\beta_{i\ell}s_{i\ell}\ \ge\ \tau+2\phi_i\sum_{r\in D_{i}\setminus\{\ell\}} s_{ir}
\qquad\forall i\in N,\ \ell\in D_i. \tag{S$\downarrow$}
\]

\emph{Sales, upper bound $\hat s_{i\ell}\le s_{i\ell}$.}
From \eqref{eq:BRs}, $\hat s_{i\ell}$ is maximized when $m_{i\ell}=\delta^B_{i\ell}\bar p$, $\sum_{k \in U_i}\hat p_{ik}=|U_{i}|\bar p$, and
$\sum_{r \in D_i \setminus {\ell}} \hat s_{ir}=0$, yielding
\[
\hat s_{i\ell}\ \le\ \frac{\ -\tau+2\beta_{i\ell}s_{i\ell}+2\delta^B_{i\ell}\bar p+2\phi_i\rho_i|U_{i}|\bar p\ }{\,2\beta_{i\ell}+2\delta^B_{i\ell}+2\phi_i\,}.
\]
Thus $\hat s_{i\ell}\le s_{i\ell}$ is ensured by
\[
-\tau+2\delta^B_{i\ell}\bar p+2\phi_i\rho_i|U_{i}|\bar p\ \le\ 2\delta^B_{i\ell}s_{i\ell}+2\phi_i s_{i\ell}
\qquad\forall i\in N,\ \ell\in D_i. \tag{S$\uparrow$}
\]

\smallskip

The four inequalities $P\downarrow$, $P\uparrow$, $S\downarrow$, $S\uparrow$  are sufficient to ensure that if \(\hat x\in\mathcal X(\bar p)
\) then \(\operatorname{br}_i(\hat x_{-i})\in\mathcal X_i(\bar p)\text{ for every }i\). It remains to show that $\bar{p}$, $\underline{\beta}$, $\overline{\delta}$ and $\overline{\phi}$ can be chosen so that these four inequalities hold simultaneously for all links. I do so in four steps. 

\smallskip

\textbf{Step 1:} choose $\bar p$ using \textup{(P$\uparrow$)}.

Recall that \textup{(P$\uparrow$)} requires
\[
\bar p \;\ge\; p_{ij} + \frac{\tau+2\phi_i\rho_i S_i}{2\alpha_{ij}}
\quad\text{\textup{(P$\uparrow$)}}.
\]
Fix a preliminary upper bound $\phi^{(0)}>0$. Since the right-hand side is increasing in $\phi_i$, it is enough to ensure \textup{(P$\uparrow$)} holds at $\phi_i=\phi^{(0)}$. Since the set of purchase coordinates is finite and $\alpha_{ij}>0$, I can choose $\tilde p$ such that
\[
\tilde p \;\ge\; p_{ij} + \frac{\tau+2\phi^{(0)}\rho_i S_i}{2\alpha_{ij}}
\quad\forall i\in N,\ j\in U_i.
\]
Finally set
\[
\bar p := \max\Big\{\tilde p,\ \max_{i\in N,\ \ell\in D_i} s_{i\ell}\Big\}.
\]
Then \textup{(P$\uparrow$)} holds for all $\phi_i\in[0,\phi^{(0)}]$ and
$\bar p\ge s_{i\ell}$ on every sales link.

\medskip
\noindent
\textbf{Step 2:} choose $\underline\beta$ using \textup{(S$\downarrow$)}.

Recall that \textup{(S$\downarrow$)} requires
\[
2\beta_{i\ell}s_{i\ell}
\;\ge\;
\tau + 2\phi_i \sum_{r\in D_i\setminus\{\ell\}} s_{ir}
\quad\forall i\in N,\ \ell\in D_i
\quad\text{\textup{(S$\downarrow$)}}.
\]
The right-hand side is increasing in $\phi_i$, so the most demanding case is $\phi_i=\phi^{(0)}$. For each sales link $i\to\ell$ I require
\[
\beta_{i\ell}
\;\ge\;
\frac{\tau + 2\phi^{(0)} \sum_{r\in D_i\setminus\{\ell\}} s_{ir}}
     {2s_{i\ell}}.
\]
Since the set of sales coordinates is finite and $s_{i\ell}>0$, define the lower bound
\[
\underline\beta :=
\max_{i\in N,\ \ell\in D_i}
\frac{\tau + 2\phi^{(0)}\sum_{r\in D_i\setminus\{\ell\}} s_{ir}}
     {2s_{i\ell}}.
\]
Then $\beta_{i\ell}\ge\underline\beta$ ensures \textup{(S$\downarrow$)} for all sales links and all $\phi_i\in[0,\phi^{(0)}]$.

\medskip
\noindent
\textbf{Step 3:} choose $\overline\delta$ using \textup{(S$\uparrow$)}.

Rewrite
\[
-\tau + 2\delta^B_{i\ell}\bar p + 2\phi_i\rho_i|U_i|\bar p
\;\le\;
2\delta^B_{i\ell}s_{i\ell} + 2\phi_i s_{i\ell}
\quad\text{\textup{(S$\uparrow$)}},
\]
as
\[
2\delta^B_{i\ell}(\bar p - s_{i\ell})
+ 2\phi_i\big(\rho_i|U_i|\bar p - s_{i\ell}\big)
- \tau \;\le\; 0.
\]
By construction \(\bar p\ge s_{i\ell}\), so the left-hand side is increasing
in \(\delta^B_{i\ell}\). At \((\delta^B_{i\ell},\phi_i)=(0,0)\), the
left-hand side equals \(-\tau<0\). By continuity, for each sales link
\(i\to\ell\), there exists a pair of positive bounds
\((\delta^*_{i\ell},\phi^*_{i\ell})\) such that \textup{(S\(\uparrow\))}
holds whenever \(0\le \delta^B_{i\ell}\le \delta^*_{i\ell}\) and \(0\le \phi_i\le \phi^*_{i\ell}.\)

That is, the pair \((\delta^B_{i\ell},\phi_i)\) is restricted to a rectangle
around \((0,0)\) on which \textup{(S\(\uparrow\))} holds.
Shrink our preliminary bound \(\phi^{(0)}\) to \(\phi^{(1)}\), if necessary,
so that \(\phi^{(1)}\le \phi^*_{i\ell}
\text{ for every }i\in N,\ \ell\in D_i.\)

This replacement does not invalidate Steps 1 and 2, since the relevant
right-hand sides in \textup{(P\(\uparrow\))} and \textup{(S\(\downarrow\))}
are increasing in \(\phi_i\).

Define
\[
\overline\delta := \min_{i\in N,\ \ell\in D_i^B} \delta^*_{i\ell}.
\]
Then $\delta_{i\ell}\le\overline\delta$ for all $\ell\in D_i^B$ guarantees $(S\uparrow)$ for all sales links and all $\phi_i\in[0,\phi^{(1)}]$.

\medskip
\noindent
\textbf{Step 4:} choose $\overline\phi$ using $(P\downarrow)$.

From \textup{(P$\downarrow$)},
\[
\tau+2\alpha_{ij}p_{ij}
\;\ge\;
2\phi_i\rho_i^2(|U_i|-1)\bar p
\quad\forall i\in N,\ j\in U_i
\quad\text{\textup{(P$\downarrow$)}}.
\]
The right-hand side is increasing in $\phi_i$, so on any interval $[0,\overline\phi]$ the most demanding case is $\phi_i=\overline\phi$. Choose $\overline\phi>0$ small enough, and impose $\overline\phi\le \phi^{(1)}$, such that
\[
\tau+2\alpha_{ij}p_{ij}
\;\ge\;
2\overline\phi\,\rho_i^2(|U_i|-1)\bar p
\quad\text{for all }i\in N,\ j\in U_i.
\]

\medskip
\noindent
The preceding choices ensure that all four boundary
inequalities hold simultaneously. I now show that
they imply that the unrestricted best-response map
preserves the proposed box.

\smallskip
Fix a firm $i$ and rivals' declarations
$\hat x_{-i}\in\prod_{k\neq i}\mathcal X_k(\bar p)$.
Let $y_i$ maximize
$\Pi_i(\cdot;\hat x_{-i},x,\theta)$ over
$\mathcal X_i(\bar p)$. This maximizer exists by
continuity and compactness and is unique by strict
concavity.

The four boundary inequalities imply that each
own-coordinate payoff derivative is nonnegative
on its lower face and nonpositive on its upper face.
At a constrained maximizer, a derivative on a lower
face must also be nonpositive, while a derivative
on an upper face must also be nonnegative.
Hence every boundary coordinate has derivative zero.
Every interior coordinate likewise has derivative zero.
Therefore,
\[
\nabla_{\hat x_i}
\Pi_i(y_i;\hat x_{-i},x,\theta)=0.
\]
Strict concavity implies that $y_i$ is the unique
unrestricted maximizer. Consequently,
\[
\operatorname{br}_i(\hat x_{-i})
\in\mathcal X_i(\bar p)
\qquad\text{for every }i.
\]

Define the stacked unrestricted best-response map by
\[
\operatorname{BR}(\hat x)
:=
\begin{bmatrix}
\operatorname{br}_1(\hat x_{-1})\\
\vdots\\
\operatorname{br}_n(\hat x_{-n})
\end{bmatrix}.
\]
Each unrestricted best response is continuous, as
established above. Thus
\[
\operatorname{BR}:\mathcal X(\bar p)
\longrightarrow\mathcal X(\bar p)
\]
is a continuous self-map.

Since $\mathcal X(\bar p)$ is nonempty, compact, and
convex, Brouwer's fixed point theorem implies that
there exists $\hat x^*\in\mathcal X(\bar p)$ such that
\[
\operatorname{BR}(\hat x^*)=\hat x^*.
\]
Because these are unrestricted best responses,
$\hat x^*$ is a Nash equilibrium of the original
reporting game. By Proposition~\ref{prop:uniqueness},
this equilibrium is unique. 

The construction can also be made uniform over purchase-penalty
coefficients satisfying $\alpha_{ij}\ge\underline\alpha>0$.
In Step 1, choose $\tilde p$ so that
\[
\tilde p
\ge
p_{ij}
+
\frac{\tau+2\phi^{(0)}\rho_i S_i}{2\underline\alpha}
\qquad
\text{for all }i\in N,\ j\in U_i,
\]
and define $\bar p$ as before. This ensures
\textup{(P$\uparrow$)} for every such purchase-penalty vector.
In Step 4, choose $\overline\phi>0$ sufficiently small,
with $\overline\phi\le\phi^{(1)}$, that
\[
\tau+2\underline\alpha p_{ij}
\ge
2\overline\phi\,\rho_i^2(|U_i|-1)\bar p
\qquad
\text{for all }i\in N,\ j\in U_i.
\]
This ensures \textup{(P$\downarrow$)} throughout the same
range of purchase-penalty coefficients. The remaining
steps are unchanged. Hence the same thresholds
$\underline\beta$, $\overline\delta$, and $\overline\phi$,
and the same purchase cap $\bar p$, apply to every
purchase-penalty vector satisfying
$\alpha_{ij}\ge\underline\alpha$.
\end{proof}

\begin{proof}[Proof of Proposition~\ref{prop:model-implied-recovery}]
The stacked first-order conditions can be written as
\[
Q(\theta)\hat x^*
=
B(\theta)x+d(\tau).
\]
Since \(B(\theta)\) is diagonal and Assumption~\ref{ass:strict-penalties} implies
that its diagonal entries \(2\alpha_{ij}\) and \(2\beta_{i\ell}\) are strictly
positive, \(B(\theta)\) is invertible. Hence
\[
x
=
B(\theta)^{-1}
\left(
Q(\theta)\hat x^* - d(\tau)
\right).
\]

Equivalently, the preceding first-order conditions can be solved coordinate by
coordinate. Define
\[
r_i^*
:=
\sum_{\ell\in D_i}\hat s^*_{i\ell}
-
\rho_i\sum_{j\in U_i}\hat p^*_{ij}.
\]
For each \(j\in U_i\),
\[
p_{ij}
=
\hat p^*_{ij}
-
\frac{\tau+2\phi_i\rho_i r_i^*}{2\alpha_{ij}},
\]
For each $\ell\in D_i$, the corresponding true sales value is
\[
s_{i\ell}
=
\begin{cases}
\displaystyle
\hat s^*_{i\ell}
+
\frac{
\tau
+2\delta_{i\ell}(\hat s^*_{i\ell}-\hat p^*_{\ell i})
+2\phi_i r_i^*
}{
2\beta_{i\ell}
},
& \ell\in D_i^B,\\[8pt]
\displaystyle
\hat s^*_{i\ell}
+
\frac{\tau+2\phi_i r_i^*}{2\beta_{i\ell}},
& \ell\in D_i\setminus D_i^B.
\end{cases}
\]
Since \(\alpha_{ij}>0\) and \(\beta_{i\ell}>0\), these expressions are
well-defined and unique. Hence \(x\) is uniquely recovered.
\end{proof}

\begin{proof}[Proof of Proposition~\ref{prop:optimal-targeting}]
I first establish the path representation under
Assumption~\ref{ass:strict-penalties}.
Under the maintained topological ordering of firms,
the proof of Proposition~\ref{prop:uniqueness} shows
that $Q(\theta)$ is block upper triangular, with
positive-definite diagonal blocks $Q_{ii}(\theta)$.
Consequently, $D(\theta)$ is invertible and
$A(\theta)=D(\theta)-Q(\theta)$ is strictly block
upper triangular.

Define
\[
H(\theta):=D(\theta)^{-1}A(\theta).
\]
Since $D(\theta)^{-1}$ is block diagonal,
$H(\theta)$ is also strictly block upper triangular.
A nonzero product contributing to a block of
$H(\theta)^r$ requires a strictly increasing sequence
of firm indices
\[
i_0<i_1<\cdots<i_r.
\]
There are only $n$ firms, so no such sequence exists
when $r=n$. Hence
\[
H(\theta)^n=0.
\]
It follows that
\[
\left(I-H(\theta)\right)
\sum_{r=0}^{n-1}H(\theta)^r
=
I-H(\theta)^n
=
I,
\]
and therefore
\[
\left(I-H(\theta)\right)^{-1}
=
\sum_{r=0}^{n-1}H(\theta)^r.
\]
Since
\[
Q(\theta)
=
D(\theta)\left(I-H(\theta)\right),
\]
I obtain
\[
Q(\theta)^{-1}
=
\left(I-H(\theta)\right)^{-1}D(\theta)^{-1}
=
\sum_{r=0}^{n-1}
\left(D(\theta)^{-1}A(\theta)\right)^r
D(\theta)^{-1}.
\]
This proves \eqref{eq:targeting-path-inverse}.
The expansion is finite because of nilpotence;
no additional convergence restriction is required.

The comparative-statics formula established above gives
\[
\frac{\partial\hat x^*(\theta)}{\partial z}
=
Q(\theta)^{-1}u_z(\theta).
\]
Using $R(\theta)=\tau h^\top\hat x^*(\theta)$ and
substituting the path representation yields
\begin{equation}
\frac{\partial R(\theta)}{\partial z}
=
\tau h^\top
\sum_{r=0}^{n-1}
\left(D(\theta)^{-1}A(\theta)\right)^r
D(\theta)^{-1}u_z(\theta).
\label{eq:marginal-revenue-path}
\end{equation}
This identity holds at every enforcement vector
satisfying Assumption~\ref{ass:strict-penalties}.

Now impose Assumption~\ref{ass:targeting}.
The feasible set $\Theta$ is compact and convex.
Its positive lower bounds on $\alpha$ and $\beta$
ensure that every $\theta\in\Theta$ satisfies
Assumption~\ref{ass:strict-penalties}.
Thus the equilibrium is uniquely defined throughout
$\Theta$ and satisfies
\[
\hat x^*(\theta)=Q(\theta)^{-1}b(\theta,x).
\]
Because $Q$ and $b$ are smooth and $Q$ is nonsingular
throughout $\Theta$, the equilibrium map, and hence
$R$, is continuously differentiable there.
In particular,
\[
W(\theta):=R(\theta)-K(\theta)
\]
is continuous on the compact set $\Theta$.
Weierstrass' theorem therefore guarantees a maximizer.

The curvature condition in
Assumption~\ref{ass:targeting} gives
\[
\nabla^2 W(\theta)
=
\nabla^2 R(\theta)-\nabla^2 K(\theta)
\prec0
\qquad\text{for all }\theta\in\Theta.
\]
Hence $W$ is strictly concave in the freely chosen
policy coordinates, and its maximizer $\theta^*$
is unique.

For any freely chosen instrument $z$ with
$\underline z<z^*<\overline z$, optimality requires
\[
\frac{\partial W(\theta^*)}{\partial z}=0,
\]
or
\[
\frac{\partial R(\theta^*)}{\partial z}
=
\frac{\partial K(\theta^*)}{\partial z}.
\]
Substituting \eqref{eq:marginal-revenue-path} evaluated
at $\theta^*$ gives \eqref{eq:optimal-targeting-path}.

If $z^*=\underline z$, only an increase in $z$ is
locally feasible, so optimality requires
\[
\frac{\partial W(\theta^*)}{\partial z}\le0.
\]
If $z^*=\overline z$, only a decrease is locally
feasible, so optimality requires
\[
\frac{\partial W(\theta^*)}{\partial z}\ge0.
\]
Combining these inequalities with
\eqref{eq:marginal-revenue-path} gives the stated
boundary conditions.
\end{proof}

\begin{proof}[Proof of \Cref{prop:ranking-reversal}]
For the consistency-monitoring instrument \(\phi_i\),
the vector \(b(\theta,x)\) does not vary with \(\phi_i\). The consistency-monitoring term for firm \(i\) is
\[
-\phi_i(w_i^\top \hat x_i)^2.
\]
Let \(a_i\in\mathbb R^d\) denote the global embedding of \(w_i\), so that
\[
a_i^\top \hat x=w_i^\top \hat x_i.
\]
Then the same term can be written in terms of the stacked declaration vector as
\[
-\phi_i(a_i^\top \hat x)^2
=
-\hat x^\top(\phi_i a_i a_i^\top)\hat x.
\]
Differentiating this term with respect to \(\hat x\) gives the contribution
\[
-2\phi_i a_i a_i^\top \hat x
\]
to the stacked first-order-condition map. Since this map is written as
\[
F(\hat x,x,\theta)=b(\theta,x)-Q(\theta)\hat x,
\]
the corresponding contribution to the global matrix \(Q(\theta)\) is
\[
2\phi_i a_i a_i^\top.
\]
Hence
\[
\frac{\partial Q(\theta)}{\partial \phi_i}
=
2a_i a_i^\top.
\]
Therefore,
\[
\frac{\partial Q(\theta)}{\partial \phi_i}\hat x^*
=
2a_i a_i^\top\hat x^*
=
2(a_i^\top\hat x^*)a_i
=
2r_i^*a_i.
\]

Holding all other enforcement instruments fixed and differentiating
\[
Q(\theta)\hat x^*(\theta)=b(\theta,x)
\]
with respect to \(\phi_i\) gives
\[
Q(\theta)\frac{\partial \hat x^*}{\partial \phi_i}
+
\frac{\partial Q(\theta)}{\partial \phi_i}\hat x^*
=
0.
\]
Thus
\[
Q(\theta)\frac{\partial \hat x^*}{\partial \phi_i}
=
-2r_i^*a_i.
\]
Since \(Q(\theta)\) is nonsingular,
\[
\frac{\partial \hat x^*}{\partial \phi_i}
=
-2r_i^*Q(\theta)^{-1}a_i.
\]

Declared VAT revenue is
\[
R(\theta)=\tau h^\top \hat x^*(\theta).
\]
Therefore, the network-adjusted marginal revenue value of increasing
\(\phi_i\) is
\[
\mathcal T_{\phi_i}(\theta)
:=
\frac{\partial R(\theta)}{\partial \phi_i}
=
-2\tau r_i^*h^\top Q(\theta)^{-1}a_i.
\]
Using the definition
\[
M_i(\theta):=h^\top Q(\theta)^{-1}a_i,
\]
I obtain
\[
\mathcal T_{\phi_i}(\theta)
=
-2\tau r_i^*M_i(\theta).
\]

Hence \(\mathcal T_{\phi_b}(\theta)>
\mathcal T_{\phi_a}(\theta)\)
if and only if \(-2\tau r_b^*M_b(\theta)>
-2\tau r_a^*M_a(\theta).\) Since \(\tau>0\), \(r_a^*<0\), \(r_b^*<0\), and
\(M_a(\theta),M_b(\theta)>0\), this inequality is equivalent to \((-r_b^*)M_b(\theta)>
(-r_a^*)M_a(\theta),\) or
\[
\frac{M_b(\theta)}{M_a(\theta)}
>
\frac{-r_a^*}{-r_b^*}.
\]
The result follows.
\end{proof}

\nocite{bangjensen2007}
\bibliographystyle{apalike}
\bibliography{Biblio}

@article{pomeranz2015,
  author  = {Pomeranz, Dina},
  title   = {No Taxation without Information: Deterrence and Self-Enforcement in the Value Added Tax},
  journal = {American Economic Review},
  year    = {2015},
  volume  = {105},
  number  = {8},
  pages   = {2539--2569},
  doi     = {10.1257/aer.20130393}
}

@article{naritomi2019,
  author  = {Naritomi, Joana},
  title   = {Consumers as Tax Auditors},
  journal = {American Economic Review},
  year    = {2019},
  volume  = {109},
  number  = {9},
  pages   = {3031--3072},
  doi     = {10.1257/aer.20160658}
}

@book{bangjensen2007,
  author    = {Bang-Jensen, J{\o}rgen and Gutin, Gregory},
  title     = {Digraphs: Theory, Algorithms and Applications},
  publisher = {Springer},
  year      = {2007},
  note      = {Corrected version of the first edition, 15 August 2007},
  url       = {https://www.cs.rhul.ac.uk/books/dbook/main.pdf}
}

@techreport{almunia2025,
  author      = {Almunia, Miguel and Henning, David and Knebelmann, Justine and Nakyambadde, Dorothy and Tian, Lin},
  title       = {Firm Networks and Tax Compliance: Experimental Evidence from {Uganda}},
  institution = {Institute for Fiscal Studies},
  type        = {Working Paper},
  number      = {25/51},
  year        = {2025},
  doi         = {10.1920/wp.ifs.2025.5125}
}

@unpublished{best2025,
  author = {Best, Michael Carlos and Grosset-Touba, Florian and Pierri, Gast{\'o}n and Sadler, Evan and Toulis, Panos},
  title  = {How to Use Third Party Reports to Collect Taxes: Experimental Evidence from {Paraguay}},
  year   = {2025},
  note   = {Research report, 22 February 2025},
  url    = {https://michaelcbest.github.io/files/BGPST_Masivos_20250222.pdf}
}

@article{keenslemrod2017,
  author  = {Keen, Michael and Slemrod, Joel},
  title   = {Optimal Tax Administration},
  journal = {Journal of Public Economics},
  year    = {2017},
  volume  = {152},
  pages   = {133--142},
  doi     = {10.1016/j.jpubeco.2017.04.006}
}

@incollection{dasguptagang2003,
  author    = {Das-Gupta, Arindam and Gang, Ira N.},
  title     = {Value Added Tax Evasion, Auditing and Transactions Matching},
  editor    = {McLaren, John},
  booktitle = {Institutional Elements of Tax Design and Reform},
  publisher = {World Bank},
  series    = {World Bank Technical Paper},
  number    = {539},
  year      = {2003},
  pages     = {25--48},
  url       = {https://documents1.worldbank.org/curated/en/438581468094173769/pdf/multi0page.pdf}
}

@article{fedeliforte1999,
  author  = {Fedeli, Silvia and Forte, Francesco},
  title   = {Joint Income-Tax and {VAT}-Chain Evasion},
  journal = {European Journal of Political Economy},
  year    = {1999},
  volume  = {15},
  number  = {3},
  pages   = {391--415},
  doi     = {10.1016/S0176-2680(99)00019-1}
}

@article{galeottigolubgoyal2020,
  author  = {Galeotti, Andrea and Golub, Benjamin and Goyal, Sanjeev},
  title   = {Targeting Interventions in Networks},
  journal = {Econometrica},
  year    = {2020},
  volume  = {88},
  number  = {6},
  pages   = {2445--2471},
  doi     = {10.3982/ECTA16173}
}

@article{gamannossirablen2020,
  author  = {{Gamannossi degl'Innocenti}, Duccio and Rablen, Matthew D.},
  title   = {Tax Evasion on a Social Network},
  journal = {Journal of Economic Behavior \& Organization},
  year    = {2020},
  volume  = {169},
  pages   = {79--91},
  doi     = {10.1016/j.jebo.2019.11.001}
}

@article{depaulascheinkman2010,
  author  = {de Paula, {\'A}ureo and Scheinkman, Jos{\'e} A.},
  title   = {Value-Added Taxes, Chain Effects, and Informality},
  journal = {American Economic Journal: Macroeconomics},
  year    = {2010},
  volume  = {2},
  number  = {4},
  pages   = {195--221},
  doi     = {10.1257/mac.2.4.195}
}

@article{liwangforthcoming,
  author  = {Li, Haonan and Wang, Xuan},
  title   = {Downstream Spillovers in Value Added Tax Enforcement:
             Evidence from {China}},
  journal = {American Economic Journal: Economic Policy},
  year    = {forthcoming},
  doi     = {10.1257/pol.20250753}
}

@article{reinganumwilde1985,
  author  = {Reinganum, Jennifer F. and Wilde, Louis L.},
  title   = {Income Tax Compliance in a Principal-Agent Framework},
  journal = {Journal of Public Economics},
  year    = {1985},
  volume  = {26},
  number  = {1},
  pages   = {1--18},
  doi     = {10.1016/0047-2727(85)90035-0}
}

@article{kuchumova2017,
  author  = {Kuchumova, Yulia (Paramonova)},
  title   = {The Optimal Deterrence of Tax Evasion: The Trade-off Between
             Information Reporting and Audits},
  journal = {Journal of Public Economics},
  year    = {2017},
  volume  = {145},
  pages   = {162--180},
  doi     = {10.1016/j.jpubeco.2016.11.007}
}

@article{luo2012,
  author  = {Luo, Jianxi and Baldwin, Carliss Y. and
             Whitney, Daniel E. and Magee, Christopher L.},
  title   = {The architecture of transaction networks:
             a comparative analysis of hierarchy in two sectors},
  journal = {Industrial and Corporate Change},
  year    = {2012},
  volume  = {21},
  number  = {6},
  pages   = {1307--1335},
  doi     = {10.1093/icc/dts007}
}

@article{balbuzanovkotowski2024,
  author  = {Balbuzanov, Ivan and Kotowski, Maciej H.},
  title   = {The property rights theory of production networks},
  journal = {Theoretical Economics},
  year    = {2024},
  volume  = {19},
  number  = {4},
  pages   = {1619--1658},
  doi     = {10.3982/TE5413}
}

\end{document}